\documentclass[referee]{raa_rb}

\usepackage{graphicx,times}
\usepackage{natbib}
\usepackage{amssymb,amsmath}
\bibpunct{(}{)}{;}{a}{}{,}

\usepackage[pagebackref=true]{hyperref}

\begin{document}

\title{Cross-Instrument Stereoscopic Disambiguation of Vector Magnetograms with Noise-Validated Reliability Criteria}

\volnopage{Vol.0 (202x) No.0, 000--000}
\setcounter{page}{1}

\author{Rui Wang
   \inst{1,2,3,*}\footnotetext{$*$Corresponding author: rwang@swl.ac.cn}
\and Chong Huang
   \inst{4,5}
\and Xiaowei Zhao
   \inst{2,6}
\and Xiaoshuai Zhu
   \inst{1,3}
\and Yihua Yan
   \inst{1,3}
\and Xiaohong Li
   \inst{7}
}

\institute{State Key Laboratory of Solar Activity and Space Weather, National Space
Science Center, Chinese Academy of Sciences, Beijing 100190, People's Republic of China\\
   \and
Key Laboratory of Space Weather, China Meteorological Administration, Beijing 100081, People's Republic of China\\
   \and
School of Astronomy and Space Sciences, University of Chinese Academy of Sciences, Beijing 100049, People's Republic of China\\
   \and
School of Electronic Information and Electrical Engineering, Huizhou University, Huizhou, 516001, People's Republic of China\\
   \and
Guangdong Provincial Key Laboratory of Electronic Functional Materials and Device, Huizhou, 516001, People's Republic of China\\
   \and
National Satellite Meteorological Center (National Center for Space Weather), China Meteorological Administration, Beijing 100081, People's Republic of China\\
   \and
Max Planck Institute for Solar System Research, Justus-von-Liebig-Weg 3, 37077 G\"ottingen\\
\vs\no
{\small Received 20XX Month Day; accepted 20XX Month Day}}

\abstract{Photospheric vector magnetograms are essential for studies of the solar magnetic field and for coronal field modeling, yet the azimuth of the transverse field is determined only modulo $180^\circ$. The stereoscopic disambiguation method (SDM) resolves this ambiguity purely from dual-perspective observations, without model assumptions. We implement SDM for two real instrument pairs, the Helioseismic and Magnetic Imager (HMI) with the High Resolution Telescope and the Full-Disc Telescope (FDT) of the Polarimetric and Helioseismic Imager (PHI), in both reverse and direct configurations, over five active regions. We identify a failure mode of the standard combination of the two SDM equations in which a noise-dominated term determines the sign used to select between them. We introduce normalized condition-number criteria that switch to the complementary equation in such pixels, choose one fixed threshold set for each instrument pair, and validate the selected values through threshold scans and independent PHI noise estimates from weak-field $B_{\rm los}$ and $B_w$ distributions. A single threshold set is fixed for each instrument pair and applied unchanged across its events, so that the thresholds are not adjusted event by event against the reference disambiguation. The reliability-guided scheme improves the agreement with the reference minimum-energy disambiguation by up to nearly 4 percentage points in all ten configurations, and reaches $95$--$96\%$ in both FDT--HMI events with the most favorable geometry. A confidence mask separates SDM--reference disagreements into noise-dominated pixels and genuine disagreement candidates, and characterizes the reduced reliability of SDM at low $\cos\eta$. SDM can thus be applied systematically across instrument pairs with noise-validated reliability criteria.
 }

\authorrunning{R. Wang et al.}
\titlerunning{Cross-Instrument Stereoscopic Disambiguation}

\maketitle

\section{Introduction}

The magnetic field of the Sun is the primary agent that governs solar activity and shapes the structure of the corona. Photospheric vector magnetograms are the main observational input for studies of active-region formation and evolution, for nonlinear force-free extrapolations of the coronal field, and for investigations of flares, coronal mass ejections, and the associated space-weather disturbances \citep{2006Solanki,2014Rui,2018Rui2,2021Wiegelmann}. The fidelity of these applications is directly limited by the accuracy and the unambiguous interpretation of the photospheric magnetic field measurements.

Vector magnetograms are obtained from the polarization of photospheric spectral lines through the Zeeman effect \citep{1897Zeeman}. Stokes inversion provides the field strength, the inclination angle with respect to the line of sight (LOS), and the azimuth of the transverse component \citep{2006Solanki,2012Scherrer,2020Solanki}. While the LOS component is determined up to its sign from the circular polarization, the azimuth of the transverse component is determined only modulo $180^\circ$, because two opposite transverse senses produce identical Stokes profiles. This is the classical $180^\circ$ ambiguity of the transverse field \citep{1994Metcalf}. It breaks the magnetic connectivity across polarity inversion lines and prevents the construction of a consistent horizontal boundary condition, so that disambiguation is an indispensable step of vector magnetogram processing.

Single-view disambiguation methods resolve the ambiguity by imposing additional assumptions on the magnetic field. The minimum-energy approach selects the configuration that minimizes the electric current density \citep{1994Metcalf}, while other methods rely on smoothness or on potential-field constraints \citep{2009Leka,2019Wang}. These assumptions are physically motivated but are not guaranteed to hold in strong-field, highly sheared regions, and the solutions are generally non-unique and sensitive to noise \citep{2009Leka}. The operational pipeline of the Helioseismic and Magnetic Imager (HMI; \citealp{2012Scherrer}) on board the Solar Dynamics Observatory (SDO; \citealp{2012Pesnell}), for instance, combines the minimum-energy method (the ME0 solution of the HMI products) with an initial potential-field guess and spatial smoothing \citep{2012Liu,2014Hoeksema}. The model dependence of single-view approaches has long been recognized as a fundamental limitation.

A purely observational alternative is offered by the dual-perspective geometry itself. When the same region is observed from two viewpoints, the difference of the two LOS projections contains the information needed to fix the sign of the transverse component. More recently, this idea has been pursued in parallel by several groups. \citet{2021Zhou}, for instance, simulated the dual-view correction of the $180^\circ$ ambiguity using analytical solutions of a force-free field and HMI magnetograms recorded at different times, and showed that a LOS magnetogram from a second viewpoint is sufficient to determine the transverse-field direction, estimating an optimal separation angle of about $30^\circ$. The stereoscopic disambiguation method (SDM) developed by \citet{2022Valori} turned the same idea into a complete and practical framework. It provides two working equations with complementary data requirements, a pixel-by-pixel combination strategy, and quality diagnostics based on the sign function and the consistency of the field component perpendicular to the common plane, and it was verified on synthetic data before being applied to observations. The application became feasible with the launch of the Solar Orbiter (\citealp{2018Muller}), whose Polarimetric and Helioseismic Imager (PHI; \citealp{2020Solanki}) provides routine full-vector magnetograms from a vantage point off the Sun--Earth line through its High-Resolution Telescope (HRT) and Full-Disk Telescope (FDT). \citet{2023Valori} presented the first application of SDM to real SO/PHI-HRT and SDO/HMI data, reporting agreement rates of $84.4\%$, $71\%$, and $86.6\%$ with the ME0 reference disambiguation for the two equations and for their combination, respectively. Along a related but distinct route, \citet{2025Zhu} derived the general three-view formulation of the LOS-based reconstruction and quantified the gain in transverse-field accuracy from additional viewpoints, and \citet{2026Zhu} applied the dual-perspective geometry to reconstruct the in-plane transverse component directly from LOS data, thereby improving the precision of part of the transverse field. A third viewpoint is not yet available in orbit. The planned Chinese Solar Polar-orbit Observatory (SPO; \citealp{2023Deng}) will provide such an opportunity, to which the present cross-instrument framework is intended to be applicable. In addition, the planned Lagrange V Solar Observatory (LAVSO; \citealp{2024Fang}, \citealp{2026Li}) would provide another viewpoint near the Sun-Earth L5 point.

The dual-perspective geometry is not restricted to a single instrument pair. HRT images a limited field of view (FOV) at a plate scale comparable to that of HMI, while FDT images the whole solar disk. Combined with HMI, the two telescopes form two observationally very different pairs. Expressed on a common physical scale (or equivalently with the plate scales reduced to 1 au), the sampling ratios of the two pairs are comparable, roughly a factor of 2--3. The two telescopes serve different purposes in SDM applications. HRT concentrates on small-scale structures, which are frequently located in quiet regions where the polarimetric signal-to-noise ratio (SNR) is low and both SDM and the ME0 reference disambiguation become less reliable. FDT covers the full disk, so that strong-field, high-SNR regions and favorable projection geometries can be selected freely, which is particularly valuable for surveying active regions and for providing boundary conditions over extended strong-field regions. A systematic demonstration of SDM across both pairs, in both disambiguation directions, is therefore a central and still missing test of the method.

Working on real data, however, immediately exposes a second, more subtle problem. In SDM the sign of the transverse field is decided by the sign of $\zeta$, which can be estimated from two alternative equations (Section 3; \citet{2023Valori}). The two estimates fail in different regimes. One estimate is controlled by a denominator that can nearly vanish when the two transverse measurements entering it nearly compensate each other; the other depends on the difference of two LOS terms and fails when that difference is dominated by noise or when its own denominator vanishes. The standard combination, which selects the equation whose ratio is closer to unity, becomes unreliable precisely in such pixels. We demonstrate this with an active region observed in 2024 October, where the baseline scheme produces a region of spurious flips inside the umbra of a sunspot. Crucially, the failure is diagnosed and the remedy is developed from the data themselves. The threshold values are fixed once for each instrument pair and then applied unchanged to its other events, while the selected values are checked against propagated HMI measurement errors and PHI-side uncertainty estimates inferred from geometric closure residuals.

In this paper we develop a cross-instrument framework for SDM and apply it systematically to two instrument pairs, SDO/HMI with SO/PHI-HRT and with SO/PHI-FDT, in both disambiguation directions and on five active regions. Guided by the failure encountered in real data, we introduce noise-validated reliability criteria that identify pixels where the sign-determining term is smaller than its estimated uncertainty and select the complementary equation, together with a confidence mask that separates SDM--ME0 disagreements into noise-dominated pixels and genuine disagreement candidates. The paper is organized as follows. Section 2 describes the observations and data, Section 3 the SDM formulation and the reliability framework, and Section 4 the results. Section 5 discusses the implications and limitations of the approach, and Section 6 summarizes the conclusions.

\section{Observations and Data}

\subsection{Instrument pairs and data products}

We analyze two instrument pairs, HMI with HRT and HMI with FDT. We use the labels reverse and direct to identify which magnetogram is being disambiguated. In the reverse configuration, the higher-resolution magnetogram is disambiguated using the lower-resolution magnetogram as the reference. In the direct configuration, the roles are exchanged and the lower-resolution magnetogram is disambiguated using the higher-resolution one. For the HRT--HMI pair this reproduces the terminology of \citet{2022Valori,2023Valori}; we apply the same convention to the FDT--HMI pair. Throughout the equations, $A$ denotes the magnetogram being disambiguated and $B$ denotes the reference magnetogram. For HRT--HMI, SDM-reverse-HRT therefore disambiguates HRT using HMI ($A={\rm HRT}$, $B={\rm HMI}$), whereas SDM-direct-HRT disambiguates HMI using HRT ($A={\rm HMI}$, $B={\rm HRT}$). For FDT--HMI, HMI is the higher-resolution member, so SDM-reverse-FDT disambiguates HMI using FDT ($A={\rm HMI}$, $B={\rm FDT}$), whereas SDM-direct-FDT disambiguates FDT using HMI ($A={\rm FDT}$, $B={\rm HMI}$). For brevity we also refer to the solution with $A$=HRT as the \emph{HRT solution}, and correspondingly to the \emph{HMI} and \emph{FDT solutions}; the instrument named in each case is the one whose field is disambiguated, not the reference. At the observing distances of our events the physical pixel sizes are about 365\,km for HMI, 118--145\,km for HRT, and 871--888\,km for FDT, so that the sampling ratios of the two pairs are comparable, roughly a factor of 2--3.

The two telescopes are suited to different observing regimes. HRT concentrates on small-scale structures, which are frequently located in quiet regions where the polarimetric SNR is low, making the evaluation of SDM difficult; moreover, the ME0 disambiguation itself relies on assumptions that are weakest in weak-field regions \citep{2014Hoeksema}. FDT, in contrast, covers the full disk, allowing us to select strong-field regions with high SNR and to choose target regions seen from favorable projection angles; the influence of the target heliocentric angle ($\cos\eta$) on the SDM performance is discussed in Section 5.

\subsection{HMI data products and the ME0 reference}

For the disambiguated HMI vector field we use the HMI ME\_720s\_fd10 series, and we take its LOS component from the same inversion as the transverse field (field strength times the cosine of the inclination), so that the map we disambiguate stays internally consistent. The higher-cadence HMI M\_45s magnetograms are only used in the reverse configuration of the HRT--HMI pair, where they place the LOS of the reference side at a time closer to the PHI observation; in every other configuration the LOS comes from the same vector product as the transverse field. As reference disambiguation we use the official HMI B\_720s series, which is disambiguated by the operational pipeline. The B\_720s data include a disambiguation bit-mask file (\texttt{disambig}). The HMI \texttt{DISAMBIG} mask depends on the confidence assigned to each pixel. In high-confidence pixels, the HMI pipeline does not choose among the potential-field acute, random-assignment, and radial-acute methods; it instead uses the ME0 simulated-annealing solution \citep{2014Hoeksema}. The same ME0 flip decision is recorded in all three disambiguation bits, so the mask value is 000 or 111. The three alternative methods are provided only in weak-field pixels, where ME0 is not applied. In this work we apply the potential-field acute determination (001), to the native azimuth to construct the reference field. In high-confidence pixels all three bits are either zero or one together, so this choice does not affect the ME0 reference. The official HMI error products (field, inclination, and azimuth errors together with their covariance maps) are used for the noise validation of the reliability thresholds (Section 3.4).

The HMI frames are selected according to the light-travel time to the target region. The PHI data record the arrival time of the same photons at Earth (\texttt{DATE\_EAR}), and we choose the 720\,s vector frame, and the 45\,s frame where it is used, as the HMI observations whose nominal time (\texttt{T\_REC}) is closest to this instant (after the TAI--UTC offset).

\subsection{FDT data and preprocessing}

The publicly released FDT data are not provided in solar-north-up orientation, so the full-disk maps must first be rotated to solar north (removing the CROTA2 rotation) and their World Coordinate System (WCS) reference pixels recomputed consistently with the rotation. The scalar fields (bmag, binc, blos) are resampled with nearest-neighbor interpolation, because cubic interpolation on the 5000\,G-truncated data produces ringing artifacts (spurious values up to 6424\,G in the old pipeline), while nearest-neighbor preserves the measured values pixel by pixel. The azimuth is an angle and cannot be interpolated directly. We convert it to two unit-vector components, interpolate these components, convert them back to an angle, and add the rotation angle back. This keeps the azimuth measured relative to solar north, as in the original Level-2 product, rather than relative to the rotated image axes. The FDT umbral peak is lower than the corresponding HMI value (e.g., 4419\,G versus 5000\,G in the 2024 October 7 event), owing to the coarse sampling of the umbral core and the near-limb viewing geometry of that event; this compression is a property of the observations and is not introduced or removable by preprocessing.

\subsection{Active-region selection}

We select five active regions (Table 1). Three of them were observed with the HRT--HMI pair (2022-03-17, the Valori et al.\ event; 2023-10-13; 2024-10-13) and two with the FDT--HMI pair (2024-10-07 and 2025-09-23). The selection favors single-polarity sunspots whenever possible, so that the transverse-field direction is anchored, with the 2024-10-07 event kept as a bipolar case. The target regions cover a range of separation angles $\gamma$ and heliocentric angles $\cos\eta$ (Table 1), which allows the dependence of the SDM performance on the observing geometry to be examined empirically.

\begin{table}
\centering
\caption{Summary of the five observed cases. Each case lists two configurations, reverse and direct. The listed quantities are the observation times in UT (second column). For a row with $A$ = HRT or FDT the entry is the time of the PHI Level-2 product; for a row with $A$ = HMI the entry is the time of the 720\,s vector data (the time of the HMI 45\,s magnetogram). HMI timestamps are given in TAI and converted here with TAI$-$UTC$=37$\,s. The remaining quantities are the disambiguated instrument $A$, the SDM--ME0 agreement rates a400 ($B_{\rm tr}>400$\,G) and a100 ($B_{\rm tr}>100$\,G), the co-registration Pearson correlation $r$, the fraction of SDM--ME0 inconsistent pixels outside the confidence mask ($M_{\rm out}$), the fraction of pixels with $|\delta B_v|>0.85$, the separation angle $\gamma$ ($^\circ$), and the heliocentric-angle cosines $\cos\eta$ of the target region as seen by HMI and by PHI.}
\label{tab:cases}
{\footnotesize
\setlength{\tabcolsep}{2pt}
\begin{tabular}{lcccccccccc}
\hline
Event & $t$ (UT) & $A$ & a400 (\%) & a100 (\%) & $r$ & $M_{\rm out}$ (\%) & $\delta
B_v{>}0.85$ (\%) & $\gamma$ & $\cos\eta_{\rm HMI}$ & $\cos\eta_{\rm PHI}$ \\
\hline
2022-03-17 & 03:44 & HRT & 83.16 & 65.36 & 0.939 & 96.51 & 4.70 & $-26.5$ & 0.662 &
0.872 \\
2022-03-17 & 03:47 (03:49) & HMI & 86.39 & 68.06 & 0.944 & 97.13 & 4.87 & $+26.5$ &
0.662 & 0.872 \\
\hline
2023-10-13 & 11:15 & HRT & 93.09 & 84.36 & 0.952 & 82.10 & 3.14 & $+70.1$ & 0.649 &
0.930 \\
2023-10-13 & 11:23 (11:20) & HMI & 91.89 & 81.82 & 0.960 & 84.91 & 5.31 & $-70.1$ &
0.649 & 0.930 \\
\hline
2024-10-13 & 09:29 & HRT & 95.02 & 91.38 & 0.952 & 88.27 & 3.09 & $+37.9$ & 0.959 &
0.710 \\
2024-10-13 & 09:35 (09:35) & HMI & 94.68 & 85.22 & 0.950 & 83.72 & 6.07 & $-37.9$ &
0.959 & 0.710 \\
\hline
2024-10-07 & 19:47 & HMI & 95.08 & 86.09 & 0.915 & 92.68 & 9.46 & $-60.2$ & 0.988 &
0.586 \\
2024-10-07 & 19:36 & FDT & 81.84 & 60.00 & 0.909 & 95.68 & 14.02 & $+60.2$ & 0.988 &
0.586 \\
\hline
2025-09-23 & 21:23 & HMI & 96.31 & 90.84 & 0.975 & 97.60 & 6.68 & $-38.8$ & 0.982 &
0.655 \\
2025-09-23 & 21:15 & FDT & 91.90 & 57.24 & 0.965 & 92.96 & 10.93 & $+38.8$ & 0.982 &
0.655 \\
\hline
\end{tabular}
}
\end{table}

\section{Methods}

\subsection{Stereoscopic disambiguation and the baseline combined
scheme}\label{sec:baseline}

Following \citet{2022Valori} (their Equations~5 and 6, reproduced here as Equations~(1) and (2); see also \citet{2023Valori}), we denote by $A$ the instrument whose vector field is to be disambiguated and by $B$ the reference instrument. In the plane defined by the two LOS directions, Equations~(1) and (2) relate the component $B_w^A$ of the A-side field along the direction $w$ perpendicular to the A-side LOS to different pairs of measured quantities, and each of them therefore fixes the sign of that component. Equation~(1) uses the transverse component of both instruments, whereas Equation~(2) uses the LOS component of both together with the transverse component of the A side only, so that it remains usable when the reference instrument provides LOS data alone.
\begin{equation}
\zeta_5=\frac{B_{\rm los}^A\sin\gamma}{B_w^A\cos\gamma-B_w^B}
=\frac{N_5}{D_5},\qquad
N_5=B_{\rm los}^A\sin\gamma,\qquad
D_5=B_w^A\cos\gamma-B_w^B,
\label{eq:z5}
\end{equation}
\begin{equation}
\zeta_6=\frac{B_{\rm los}^B-B_{\rm los}^A\cos\gamma}{B_w^A\sin\gamma}
=\frac{N_6}{D_6},\qquad
N_6=B_{\rm los}^B-B_{\rm los}^A\cos\gamma,\qquad
D_6=B_w^A\sin\gamma,
\label{eq:z6}
\end{equation}
where $\gamma$ is the separation angle between the two LOS directions; $N_5$ and $D_5$ are the numerator and denominator of Equation~(1), and $N_6$ and $D_6$ those of Equation~(2). The sign of the disambiguated transverse component is that of the selected $\zeta$. We call this selection between the two equations the combined scheme, and it serves as our baseline. Throughout this paper we compare this baseline combined scheme, which selects, pixel by pixel, the equation whose $|\zeta|$ is closer to unity, with the reliability-guided scheme described in Section 3.3.

\begin{figure*}[ht!]
\centering
\includegraphics[width=0.96\textwidth]{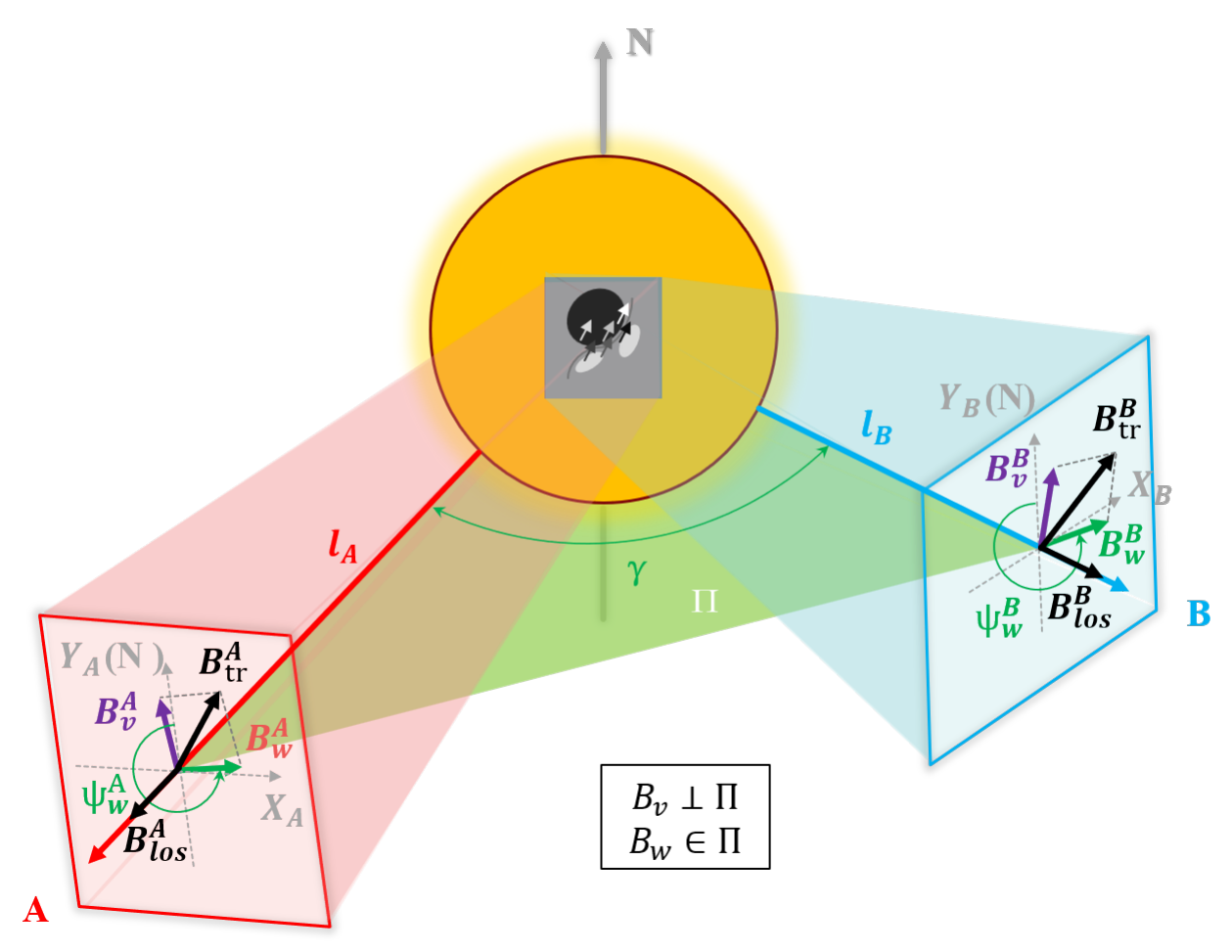}
\caption{Geometry and field components entering Equations~(1) and~(2). The frames A and B denote, respectively, the magnetogram to be disambiguated and the reference magnetogram; their roles are exchanged between the reverse and direct configurations. The red and blue center lines indicate the unit LOS vectors $\hat\ell_A$ and $\hat\ell_B$, and $\gamma$ is their signed separation angle in the common plane $\Pi$. In each local image frame, the black arrow $\mathbf B_{\rm tr}$ is resolved into the green component $B_w$ along $\hat w$ and the purple component $B_v$ perpendicular to $\Pi$, while the black arrow along the LOS denotes $B_{\rm los}$. The azimuth $\psi_w$ is measured from solar north $N$ to $\hat w$. The gray $X$ and $Y$ axes are the detector image coordinates, with $Y$ closely aligned with solar north. Equation~(1) requires $B_{\rm los}^A$, $B_w^A$, and $B_w^B$, whereas Equation~(2) requires $B_{\rm los}^A$, $B_{\rm los}^B$, and $B_w^A$.}
\label{fig0}
\end{figure*}

\subsection{Registration}

Following \citet{2023Valori}, the reference magnetogram is remapped onto the target grid before the SDM equations are applied. Our alignment proceeds in two stages. For the HRT--HMI pair, phase correlation on $4\times$ downsampled images first provides a coarse shift, which is then refined in the full-resolution target grid by a local Pearson-correlation grid search, in which the remapped reference image is translated by each candidate shift; a shift is accepted only if it improves the current Pearson coefficient, and a parabolic fit provides the sub-pixel correction. The downsampled phase correlation is only a fast initialization step. The FDT--HMI pair is aligned without such a coarse step. Its full-disk image cannot be represented by a simple translation on the target grid, so the search starts from the WCS-based initial geometry and evaluates each candidate shift through a full WCS remap of the FDT image, extending the range adaptively until the Pearson coefficient stops improving. Both schemes therefore refine the alignment at full resolution by directly maximizing the Pearson correlation. We prefer this approach over iterative full-resolution phase correlation, which in the 2023-10-13 HRT--HMI case drifted $\sim$115~px from the correct solution.

\subsection{Reliability-guided selection criteria}

Equation~(1) fails when $D_5$ nearly vanishes, i.e., when $B_w^A\cos\gamma\simeq B_w^B$; Equation~(2) fails when its numerator $N_6$ is the difference of two nearly equal LOS terms, or when $B_w^A\simeq0$ (the geometric factor of the denominator vanishes). We define the normalized condition numbers
\begin{equation}
r_5=\frac{|D_5|}{|B_w^A\cos\gamma|+|B_w^B|},\qquad
r_6=\frac{|N_6|}{|B_{\rm los}^B|+|B_{\rm los}^A\cos\gamma|}.
\label{eq:rcrit}
\end{equation}
A small $r_5$ means that the two observed transverse components nearly compensate and the sign of $\zeta_5$ is set by noise. With the geometric identity $N_6\equiv D_6=B_w^A\sin\gamma$ (valid when the two instruments measure the same physical field), $r_6$ is small both when the two LOS terms nearly compensate and when $B_w^A\simeq0$, so a single criterion covers the two failure modes of Equation~(2). 

A value of $r_5$ or $r_6$ close to zero indicates that the relevant difference is small relative to the magnitudes of the terms entering it, so that the corresponding equation is ill-conditioned. A value close to unity indicates that the difference remains a substantial fraction of those magnitudes, so that the equation is well conditioned. The reliability-guided scheme then applies the following rules independently at each pixel.

\begin{enumerate}
\item \emph{Equation~(1) diagnostic.}
Equation~(1) is marked unreliable when $r_5<t_5$, or when
$|B_w^A\cos\gamma|+|B_w^B|<50$~G. The second condition prevents the
condition number from becoming numerically undefined when both transverse
terms are close to zero.

\item \emph{Equation~(2) diagnostic.}
Equation~(2) is marked unreliable when $r_6<t_6$. Because
$N_6\equiv D_6=B_w^A\sin\gamma$ when the two instruments measure the
same physical field, this condition identifies both a case in which the
two LOS terms nearly compensate each other and the case $B_w^A\simeq0$.

\item \emph{Single-failure rule.}
If only one of the two equations is marked unreliable, the complementary
equation is used.

\item \emph{No-failure rule.}
If neither equation is marked unreliable, the baseline rule is retained
and the equation whose $|\zeta|$ is closer to unity is used.

\item \emph{Double-failure rule.}
If both equations are marked unreliable, Equation~(2) is retained. This
choice is empirical, but it gives better agreement with the reference
disambiguation than either Equation~(1) or the $|\zeta|$-closer rule in
all configurations considered here.

\item \emph{Strong-field guard.}
If the two equations select opposite signs, the pixel satisfies
$B_{\rm tr}>1500$~G and $|B_{\rm los}|>2000$~G, and
$r_5\ge0.5$, Equation~(1) is used. This guard takes precedence over the
single-failure, no-failure, and double-failure rules.
\end{enumerate}

The thresholds $t_5$ and $t_6$ are $0.7$ and $0.25$ for the
FDT--HMI pair, and are both $0.1$ for the HRT--HMI pair. They are
semi-empirical operating thresholds rather than universal constants. The
numerical values were selected from threshold scans and then checked
against the propagated error estimates described in Section~3.4. A single
threshold pair is fixed for each instrument pair and applied unchanged to
all of its events and to both disambiguation directions.

\subsection{Error propagation, noise validation, and the confidence mask}

Official error products exist only for HMI. When HMI is one side of a pair, we propagate its error products (field, inclination, and azimuth $1\sigma$ maps together with the field--inclination, inclination--azimuth, and field--azimuth correlation maps) into the uncertainties of the transverse component along $w$, the out-of-plane component $B_v$, and the LOS component. For the other side of the pair, i.e., HRT or FDT in either role, we invert the two geometric closure residuals,
\begin{equation}
r_{\rm los}=N_6-D_6,\qquad r_w=N_5-D_5,
\label{eq:closure}
\end{equation}
which vanish for noise-free, perfectly co-registered observations of the same vector field, to recover its LOS and transverse variances after subtracting the known HMI-side contributions. The resulting $\sigma_{D_5}$ and $\sigma_{N_6}$ then define the used-term SNRs $|D_5|/\sigma_{D_5}$ and $|N_6|/\sigma_{N_6}$. The full residual-based derivation, including the case in which the official errors are available for either side, is given in Appendix~\ref{app:residual}.

The same error budget defines a confidence mask that marks pixels that pass the reliability conditions. Three conditions must hold simultaneously. The SNR of the used term must exceed 3; the pre-flip out-of-plane component must satisfy $|B_v^A|>3\sigma_{B_v^A}$, so that the sign flip is not decided by noise; and the Valori criterion $|\delta B_v|<0.85$ must be met, with $\delta B_v$ the normalized difference of the two estimates of the out-of-plane component. The mask is computed over the full FOV, while the evaluation of SDM versus ME0 disagreements is restricted, as usual, to pixels with $B_{\rm tr}>400$~G and $B_{\rm tr}>100$~G on both sides. The SDM solution and the ME0 reference are counted as disagreeing when their transverse azimuths differ by $90^\circ$ or more, which for the $180^\circ$ ambiguity of the azimuth is equivalent to requiring that they select opposite senses. We express the agreement as the fraction of pixels whose transverse azimuths agree, evaluated over the pixels with $B_{\rm tr}>400$~G (a400) and with $B_{\rm tr}>100$~G (a100).

The closure residuals contain contributions beyond the statistical error of PHI, including the HMI error, residual registration error, resolution and point-spread function (PSF) differences, formation-height differences, and differences between the two inversions. To validate the PHI side independently, we estimate its statistical component from quiet-Sun weak-field regions. The quiet Sun is not treated as a strictly balanced-flux background. It contains spatially coherent structures, such as magnetic network, mixed-polarity patches, and spatially organized horizontal fields. We therefore do not require flux balance in every selected patch. Instead, we collect many $B_{\rm los}$ and $B_w$ samples from weak-field tiles and estimate the random noise contribution from differences between neighboring pixels.

To implement this approach, we select non-overlapping tiles from the PHI products using the PHI field strength and rejecting invalid pixels. Both HRT and FDT in this section are the disambiguated instruments. HRT tiles contain $20\times20$ pixels, while FDT tiles contain $10\times10$ native pixels. The smaller FDT tile keeps its physical footprint comparable to the HRT analysis and provides 100 samples per tile. The median heliocentric angle of each tile is chosen to match that of the target active region, so that the selected patches sample the same projection and foreshortening regime. Tiles with strongly unbalanced signed $B_{\rm los}$ or $B_w$ flux are rejected in the first selection stages and receive a larger penalty during ranking. For a component $X$ equal to either $B_{\rm los}$ or $B_w$, the random-noise scale is estimated from the horizontal and vertical adjacent-pixel differences $\Delta X$ as
\begin{equation}
\sigma_X^{\rm sp}=\frac{1.4826\,\mathrm{median}\left(\left|\Delta X-\mathrm{median}(\Delta X)\right|\right)}{\sqrt{2}}.
\label{eq:spdiff}
\end{equation}
This estimator follows the median-absolute-deviation approach of \citet{1993Rousseeuw}, in which the factor $1.4826$ converts the median absolute deviation into the standard deviation of a Gaussian distribution. If two neighboring measurements have independent errors of the same variance, the variance of their difference is twice the single-pixel variance, so dividing by $\sqrt{2}$ recovers the pixel-scale error. A spatially smooth field changes little between adjacent pixels, while the measurement error does not. The operation therefore suppresses the spatially coherent part of the weak field and leaves a random component dominated by measurement noise. The width of the original component distribution, by contrast, still contains both the measurement noise and the resolved weak field.

\begin{figure*}[ht!]
\centering
\includegraphics[width=0.86\textwidth]{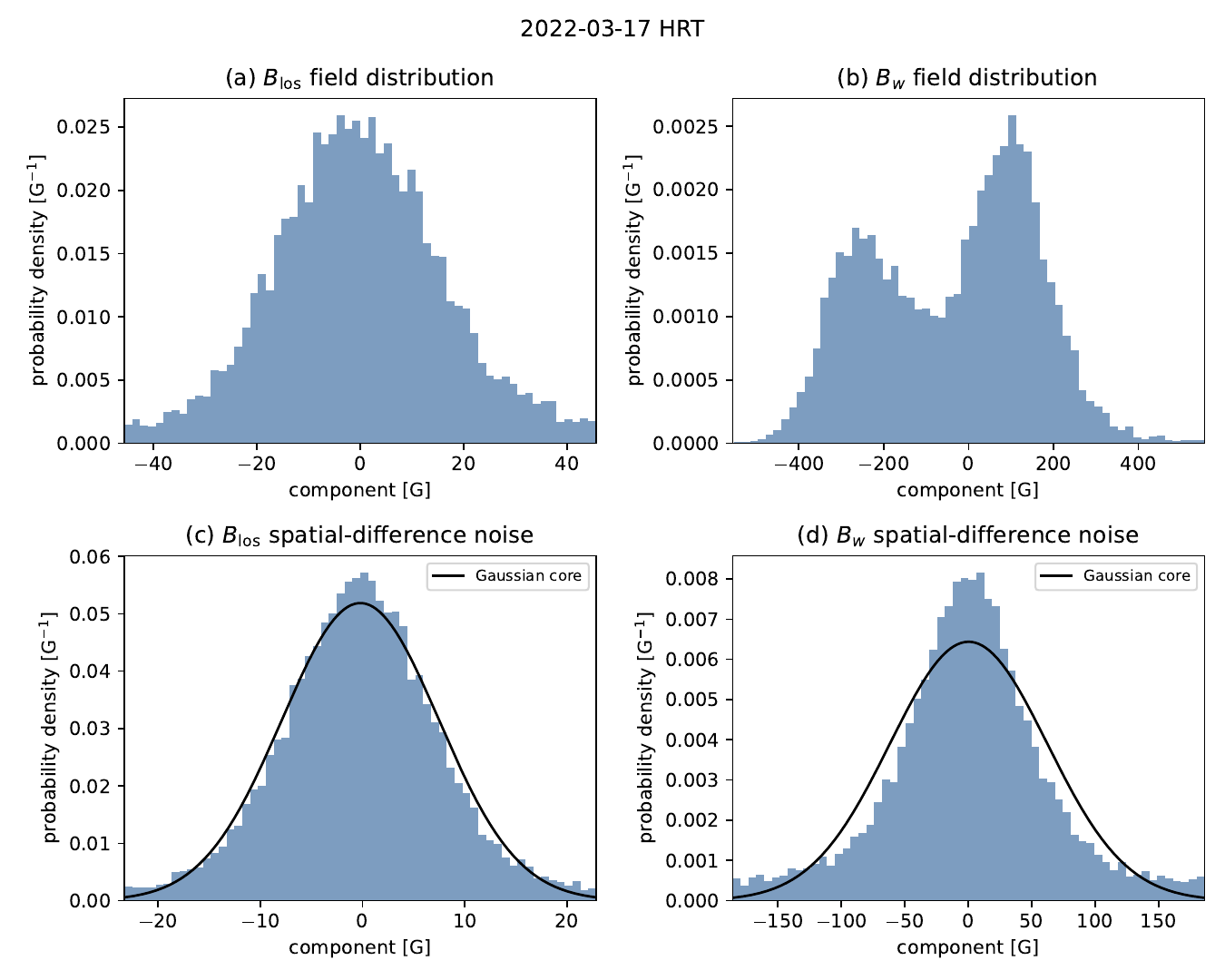}
\caption{Weak-field statistical-noise test for the 2022 March 17 PHI-HRT observation. (a) Distribution of $B_{\rm los}$ after subtracting the median of each selected $20\times20$ tile. (b) The same for $B_w$. (c) Distribution of adjacent-pixel differences in $B_{\rm los}$ after division by $\sqrt{2}$. (d) The same for $B_w$. The black curves show Gaussian core fits to the difference distributions. The vertical axes are probability densities in G$^{-1}$.}
\label{fig:phi_noise_main}
\end{figure*}

\begin{table*}[ht!]
\centering
\caption{Weak-field error estimates for the five PHI products. HRT values use $20\times20$ pixel tiles and FDT values use $10\times10$ native pixel tiles. ``Distribution'' is the Gaussian-core standard deviation of the signed component distribution and includes real weak-field structure. ``$\sigma^{\rm sp}$'' is the spatial-difference estimate of Equation~(\ref{eq:spdiff}) and represents the pixel-scale statistical noise. ``$\sigma^{\rm cl}$'' is the median PHI-side error recovered from the SDM closure residuals inside the selected tiles. $\mu$ is the median heliocentric-angle cosine. All distribution widths and $\sigma$ values are in gauss. Entries marked unresolved are explained in the text.}
\label{tab:phi_noise}
{\footnotesize
\setlength{\tabcolsep}{4pt}
\begin{tabular}{lccccccccc}
\hline
Event & PHI & Tiles & $\mu$ & Distribution $B_{\rm los}$ & $\sigma_{\rm los}^{\rm sp}$ & $\sigma_{\rm los}^{\rm cl}$ & Distribution $B_w$ & $\sigma_w^{\rm sp}$ & $\sigma_w^{\rm cl}$ \\
\hline
2022-03-17 & HRT & 24 & 0.849 & 15.2 & 7.5 & 25.2 & 185.2 & 61.9 & 139.8 \\
2023-10-13 & HRT & 20 & 0.919 & 22.8 & 7.5 & 109.8 & 147.0 & 37.4 & 155.2 \\
2024-10-13 & HRT & 6 & 0.704 & 19.7 & 6.1 & 37.4 & 180.3 & 53.2 & 77.1 \\
2024-10-07 & FDT & 14 & 0.586 & 11.1 & 8.4 & unresolved & 131.3 & 111.2 & 131.8 \\
2025-09-23 & FDT & 24 & 0.655 & 10.0 & 5.7 & 74.9 & 110.0 & 91.8 & unresolved \\
\hline
\end{tabular}
}
\end{table*}

The 2022 March 17 HRT estimate provides an external check on Equation~(\ref{eq:spdiff}). The resulting scales are $7.5$~G for $B_{\rm los}$ and $61.9$~G for $B_w$, close to the quiet-Sun PHI-HRT values of $8.47$ and $64$~G reported by \citet{2023Valori}. Each tile is centered on its own median before the tiles are combined. This removes a constant offset within each patch and prevents tile-to-tile mean differences from dominating the distribution width. The component distributions in panels~(a) and~(b) of Figure~\ref{fig:phi_noise_main} include both random noise and real spatially organized weak field. The double-peaked $B_w$ distribution therefore does not represent a Gaussian measurement-noise distribution, which is why Equation~(\ref{eq:spdiff}) is required in addition to the distribution width. Where the closure yields a positive PHI-side variance, the inferred error is larger than the spatial-difference estimate, as expected because the closure variance also contains the cross-instrument terms listed above.

\begin{figure*}[ht!]
\centering
\includegraphics[width=0.94\textwidth]{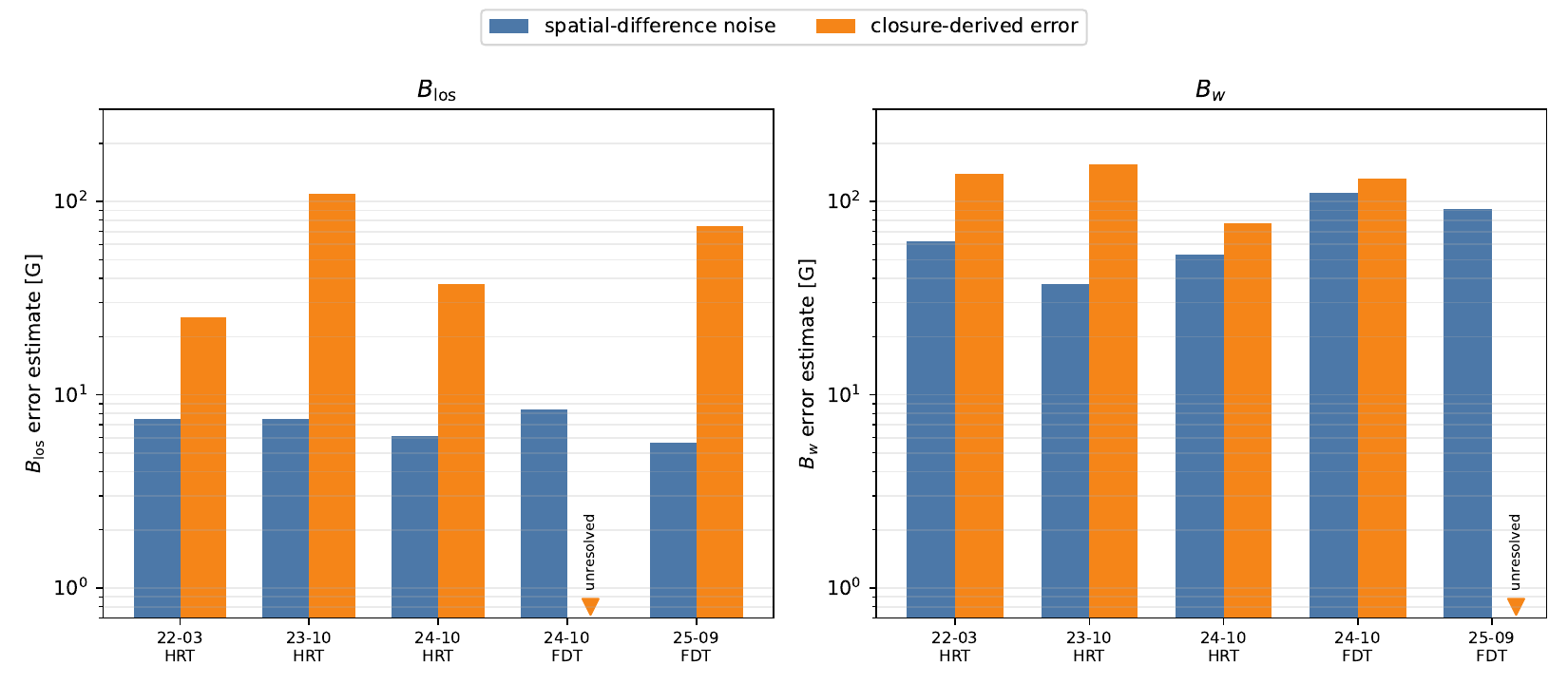}
\caption{Comparison of PHI error estimates for the five events. The blue bars show the spatial-difference statistical noise $\sigma^{\rm sp}$, and the orange bars show the PHI-side error $\sigma^{\rm cl}$ recovered from the SDM closure residuals. The left panel shows $B_{\rm los}$ and the right panel shows $B_w$. Triangles mark the component for which the inferred PHI variance is non-positive. FDT values are evaluated on the native pixel grids.}
\label{fig:phi_noise_compare}
\end{figure*}

The FDT analysis gives a resolved closure error of $131.8$~G for $B_w$ in the 2024 event, while the corresponding $B_{\rm los}$ variance is non-positive and is marked unresolved. In the 2025 event the situation is reversed, with a resolved $B_{\rm los}$ error of $74.9$~G and an unresolved $B_w$ variance. An unresolved entry means that the closure residual does not contain enough information to recover a positive PHI-side variance. It should not be interpreted as zero error but rather as an indication that the closure estimate cannot provide a numerical upper bound for this component. Figure~\ref{fig:phi_noise_compare} summarizes the comparison, and the triangles mark the unresolved cases.

For the components with a positive closure variance, the closure-derived error is larger than the spatial-difference noise. The ratios range from about $1.2$ to $14.6$ across the five events, which is consistent with an error estimate that also includes instrumental differences and the effects of different pixel footprints, resampling, and unresolved small-scale structure. The weaker closure performance of FDT is most likely explained by its coarser native sampling and its less favorable projection. The FDT pixel is about 2.4 times larger than the HMI pixel, and the HMI data must be averaged over each FDT footprint before the closure is evaluated.  The closure residual therefore also contains differences produced by small-scale magnetic structure that FDT cannot resolve. Both FDT regions are observed at low heliocentric-angle cosines, 0.586 and 0.655, so the transverse field is foreshortened and its SNR is reduced. These factors provide a plausible explanation for why one field component is unresolved in each FDT event. The difference between the unresolved components may also reflect the different roles of LOS and transverse projection errors and the different magnetic structures of the two regions. A larger sample is required to establish their relative importance quantitatively.

\section{Results}

\subsection{FDT--HMI disambiguation of the 2024 October 7 event}
\label{sec:case20241007}

We begin with the event of 2024 October 7 (Table~\ref{tab:cases}), in which a $\beta$-type sunspot group was observed simultaneously by SDO/HMI and SO/PHI-FDT. Here a large spot of positive polarity is accompanied by diffuse flux of the opposite polarity, whereas in the remaining cases of our sample the strong field is concentrated in a single spot, which anchors the direction of the transverse field (Section~2). The two LOS directions are separated by a large angle ($|\gamma|\simeq60^\circ$), and the magnetogram to be disambiguated is the HMI one ($A$), the FDT image serving as the reference ($B$); this is the reverse configuration of the FDT--HMI pair. In this subsection we compare the baseline combined scheme of Section~3.1, which at each pixel selects the equation whose $|\zeta|$ is closer to unity, with the reliability-guided scheme of Section~3.3, and we use the HMI official ME0 product as an independent reference.

\begin{figure*}[ht!]
\includegraphics[scale=0.8]{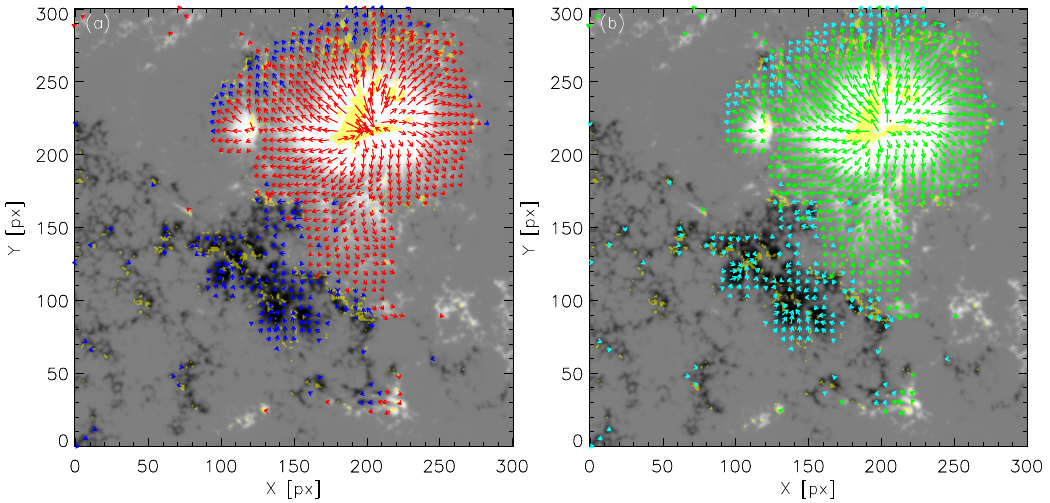}
\caption{Disambiguation of the 2024 October 7 active region with the \emph{baseline} combined scheme. (a) HMI vector magnetogram disambiguated using the FDT information; (b) the same magnetogram disambiguated using the HMI official ME0 product. The grayscale background is $B_{\rm los}$ saturated at $\pm1500$~G. Arrows show the transverse field at pixels with $B_{\rm tr}>400$~G, in red (green) where $B_{\rm los}>0$ and in blue (cyan) where $B_{\rm los}<0$, for panels (a) and (b), respectively. The yellow shading marks the pixels where the two disambiguations disagree.}
\label{fig1}
\end{figure*}

\begin{figure*}[ht!]
\includegraphics[scale=0.8]{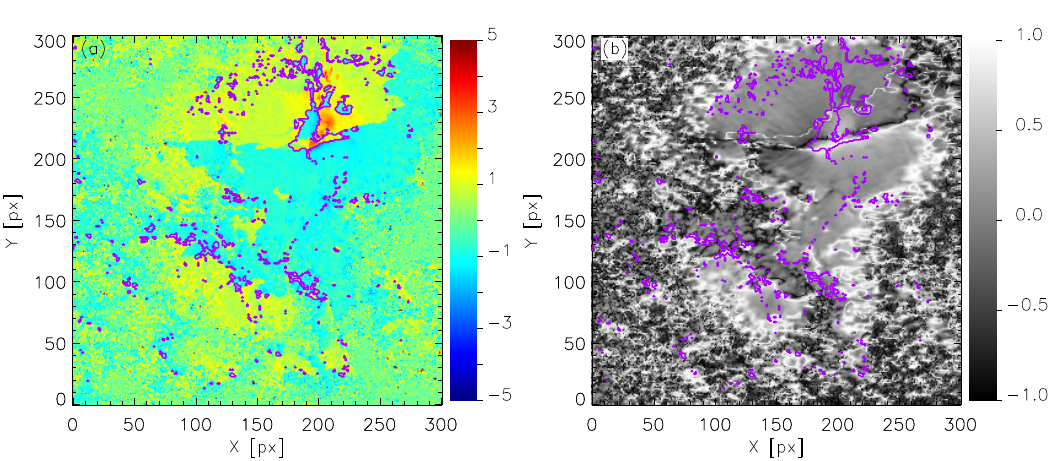}
\caption{Maps characterizing the baseline solution of the 2024 October 7 event. (a) $\zeta$ of the combined scheme. (b) $\delta B_v$. In both panels the purple contour encloses the pixels where SDM and ME0 disagree.}
\label{fig2}
\end{figure*}

Figure~\ref{fig1} shows the two disambiguated magnetograms. Over most of the field the SDM solution and the ME0 reference agree, but a compact patch inside the umbra of the positive-polarity spot is disambiguated in the opposite sense. The yellow shading, which marks the pixels where the two solutions disagree, also covers part of the moat to the north of that spot and scattered pixels of the surrounding weak-field regions. The overall agreement of the baseline solution with ME0 is $91.7\%$ over the $B_{\rm tr}>400$~G mask. The map of $\zeta$ in Figure~\ref{fig2}a shows that the patch is a region of negative $\zeta$ embedded in an umbra in which $\zeta$ is otherwise positive, and that it coincides almost exactly with the shaded pixels.

\begin{figure*}[ht!]
\includegraphics[scale=0.8]{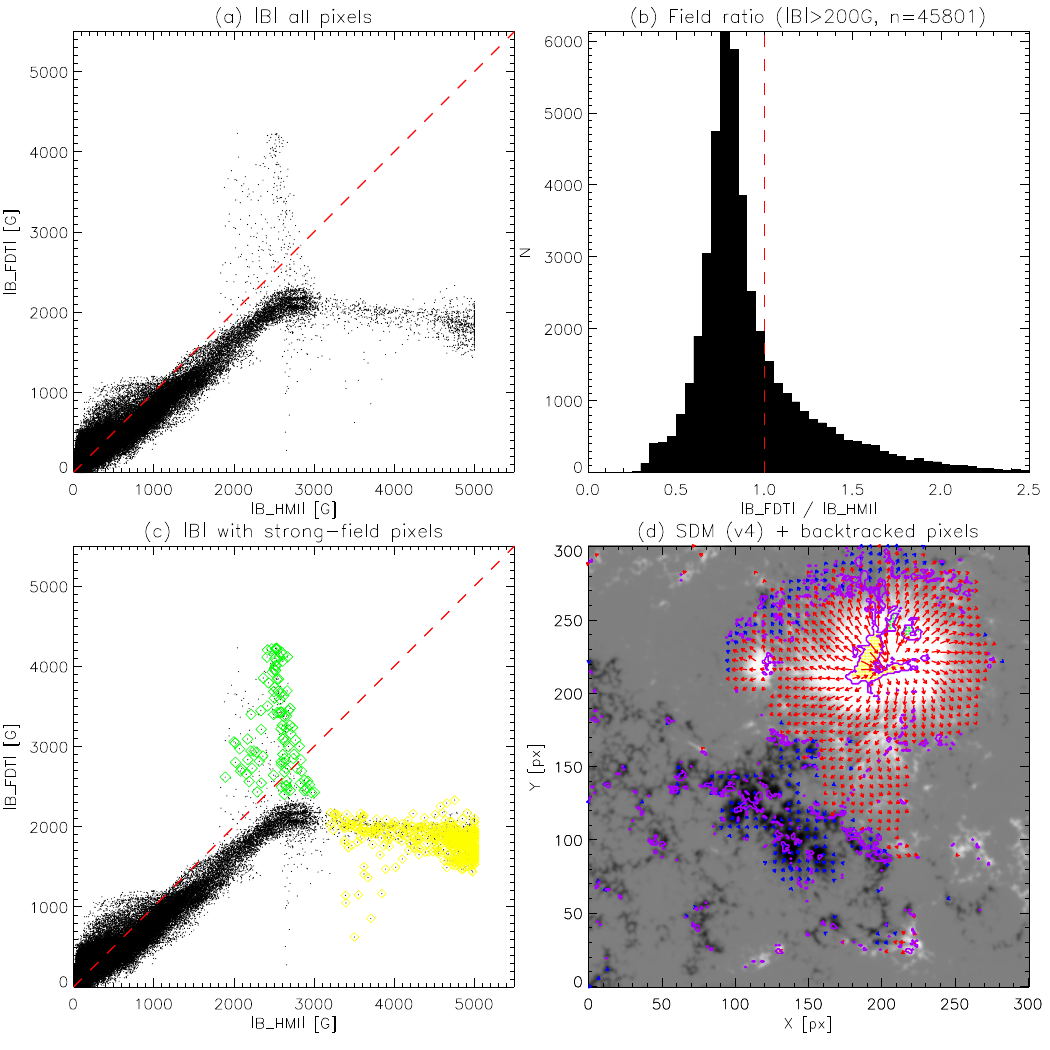}
\caption{Comparison of the field strengths measured by HMI and by FDT for the 2024 October 7 event. (a) $|B|$ from FDT against $|B|$ from HMI for all pixels of the sub-domain; the dashed line marks equal field strengths. (b) Distribution of the ratio $|B|_{\rm FDT}/|B|_{\rm HMI}$ for pixels with $|B|>200$~G ($n=45\,801$); the dashed line marks unity. (c) As panel~(a), with the strong-field subsets highlighted as diamonds, in yellow for $|B|_{\rm HMI}>3200$~G and in green for $|B|_{\rm FDT}>2400$~G. (d) The two subsets backtracked onto the baseline SDM magnetogram of Figure~\ref{fig1}a; the thin purple contours outline the pixels where SDM and ME0 disagree.}
\label{fig3}
\end{figure*}

The failure of the combination of the two SDM equations is attributed by \citet{2023Valori} to a large normalized difference $\delta B_v$ between the two estimates of the out-of-plane component. For this event that criterion does not account for the disagreement. As panel~(b) of Figure~\ref{fig2} shows, only the edge of the region of negative $\zeta$ coincides with large $|\delta B_v|$, while most of the disagreeing pixels in the umbra are located at moderate $|\delta B_v|$. The comparison of the two data sets in Figure~\ref{fig3} indicates where the problem lies.

Figure~\ref{fig3} compares the field strengths measured by the two instruments pixel by pixel. The distribution does not follow the diagonal of equal field strengths. In the strong-field regime the points split into two branches, one in which the HMI field exceeds the FDT field and one in which the converse holds, and the histogram of the field ratio is correspondingly broad, with a tail that reaches $|B|_{\rm FDT}/|B|_{\rm HMI}\simeq2$. Panels~(c) and~(d) isolate the two extreme subsets, $|B|_{\rm HMI}>3200$~G (yellow diamonds) and $|B|_{\rm FDT}>2400$~G (green diamonds). Backtracked onto the magnetogram, they are concentrated in the umbra of the positive-polarity spot and in the region immediately north of it, i.e.\ inside the region covered by the yellow shading of Figure~\ref{fig1}. That shaded region, however, is larger than these two subsets.

We also quantify the strong-field disagreement for pixels in which both instruments report field strengths above 1000~G. There are 10\,842 such pixels. The median ratio $B_{\rm FDT}/B_{\rm HMI}$ is 0.80, so the FDT field is typically about $20\%$ lower than the HMI field. For each matched pixel we transform the FDT transverse vector into the HMI image frame and measure the angle between the HMI and FDT transverse-field directions. Since a transverse direction is defined modulo $180^\circ$, an angle $\theta>90^\circ$ is replaced by $180^\circ-\theta$. The median of these per-pixel angles is $20.2^\circ$. The median of $|N_6-D_6|$ is 508~G. For pixels in which both measurements exceed 2000~G, the median field-strength ratio is 0.79, the median transverse-field angle is $23.1^\circ$, and the median of $|N_6-D_6|$ is 597~G. The disagreement is not confined to a small set of extreme outliers. About $51\%$ of the pixels above 1000~G have a field-strength ratio that differs from unity by more than $20\%$, about $50\%$ have a transverse-field angle greater than $20^\circ$, and about $51\%$ satisfy $|N_6-D_6|>500$~G.

The normalized condition numbers $r_5$ and $r_6$ diagnose whether Equations~(1) and~(2) are numerically ill-conditioned. They cannot by themselves confirm that the HMI and FDT measurements describe a mutually consistent vector field. A pixel can therefore have well-conditioned denominators and numerators while its reconstructed sign is still biased by cross-instrument differences in field strength and direction. The assumption that both instruments measure the same vector field at corresponding pixels therefore becomes least secure where the field is strongest. The strong-field guard introduced below is a targeted mitigation for the umbral failure identified in this event. It does not solve the general problem of inconsistent measurements, and the remaining pixels of this type should be interpreted together with the closure residual and confidence mask.

This is the case in particular for the numerator of Equation~(2), $N_6=B_{\rm los}^B-B_{\rm los}^A\cos\gamma$. Inside the umbra the field is nearly aligned with the LOS, and the two LOS components are several times larger than the transverse ones ( $|\tilde{B}_{los}| \approx$ 3.2~kG and  $\tilde{B}_{tr} \approx$ 1.2~kG for this event). The component $N_6$ is formed as the difference of the two LOS values, so that its sign is governed by the difference between the HMI and FDT measurements of the same field rather than by the field itself. The data of this event support this reading. If the two data sets were mutually consistent, $N_6$ would equal the value obtained from the transverse field alone, $D_6=B_w^A\sin\gamma$. In the umbra the median of $|D_6|$ is about $1000$~G, whereas the median of $|N_6-D_6|$ is about $1400$~G and the residual exceeds $|D_6|$ in $71\%$ of the umbral pixels. Since this residual is the error estimate of $N_6$, the error of $N_6$ in the umbra exceeds the value that $N_6$ should take, so that the sign returned by Equation~(2) is not determined by the field. This error originates from the discrepancy between the two instruments in strong fields (Figure~\ref{fig3}). We therefore introduced a strong-field guard, which decides in favor of Equation~(1) whenever the two equations give opposite signs inside umbral pixels ($B_{\rm tr}>1500$~G, $|B_{\rm los}|>2000$~G) and the denominator of Equation~(1) is not itself reduced to a small value relative to its two input terms. The guard affects $2.5\%$ of the pixels in the $B_{\rm tr}>400$~G mask and changes the sign of $44\%$ of them; the fraction of pixels that disagree with ME0 falls from $8.3\%$ to $7.5\%$, which corresponds to a gain of $0.9$ percentage points in a400. The guard corrects pixels in the umbra only, and these represent about one tenth of the disagreements of the baseline solution, so that the guard alone cannot account for them. The remaining disagreements must have a different origin, and identifying it requires judging which of the two equations is usable at each pixel instead of comparing $|\zeta|$ with unity.

\begin{figure*}[ht!]
\includegraphics[scale=0.70]{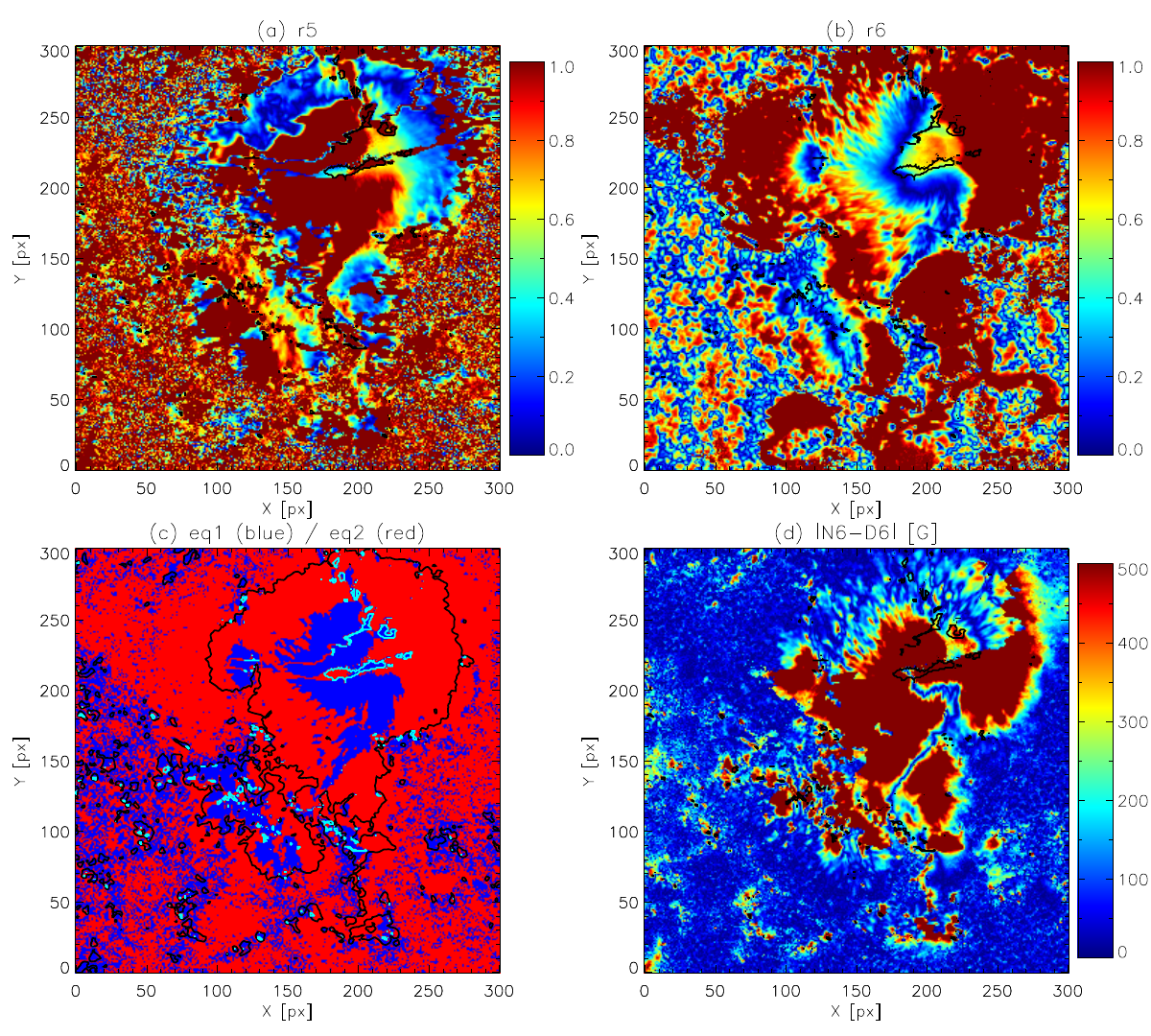}
\caption{Reliability diagnostics of the combined solution for the 2024 October 7 event. (a) Condition number $r_5$ of the denominator of Equation~(1). (b) Condition number $r_6$ of the numerator of Equation~(2). (c) Equation adopted at each pixel. (d) Unsigned closure residual $|N_6-D_6|$ in gauss. The thin overlaid contours mark the boundary of the region where SDM and ME0 disagree, and the additional contour in panel~(c) is $|B_{\rm HMI}|=500$~G.}
\label{fig6}
\end{figure*}

That judgment is what the two normalized condition numbers of Section~3.3 quantify, and Figure~\ref{fig6} shows their spatial distribution for this event. The condition number of the denominator of Equation~(1), $r_5$, is close to unity over most of the field and in the umbra of the main spot, but it drops below the threshold $r_5=0.7$ in the moat surrounding that spot and in the surrounding weak-field regions (panel a). There the two transverse components $B_w^A\cos\gamma$ and $B_w^B$ nearly compensate, $D_5$ becomes small, and the sign of $\zeta_5$ is decided by noise. The condition number of the numerator of Equation~(2), $r_6$, behaves in a complementary way (panel b). It is large in the moat, where the two LOS measurements differ substantially, and it drops in the central and eastern part of the region, where $N_6$ becomes small. A small value of either quantity means that the difference between the two terms entering it is small, so that the sign of the corresponding $\zeta$ no longer carries information from the field. Panel~(c) shows which equation is finally adopted at each pixel. Equation~(1), in blue, is used in the umbra of the main spot, where the field is strong and nearly vertical, while Equation~(2), in red, is used over the moat and the surrounding weak-field regions, where the difference of the LOS measurements is the usable quantity. The map makes explicit that the region of negative $\zeta$ in the umbra is \emph{not} produced by a near-compensation of $D_5$, for there $r_5\simeq1$, but by an incorrect choice between the two equations. That patch is the one that the strong-field guard introduced above corrects, and it is not accessible to the two criteria, because over most of it $r_6$ stays above its threshold and Equation~(2) therefore still counts as usable. The criteria act elsewhere, in the moat and in the surrounding weak field, where panels~(a) and~(b) show $r_5$ or $r_6$ falling below its threshold.

\begin{figure*}[ht!]
\includegraphics[scale=0.8]{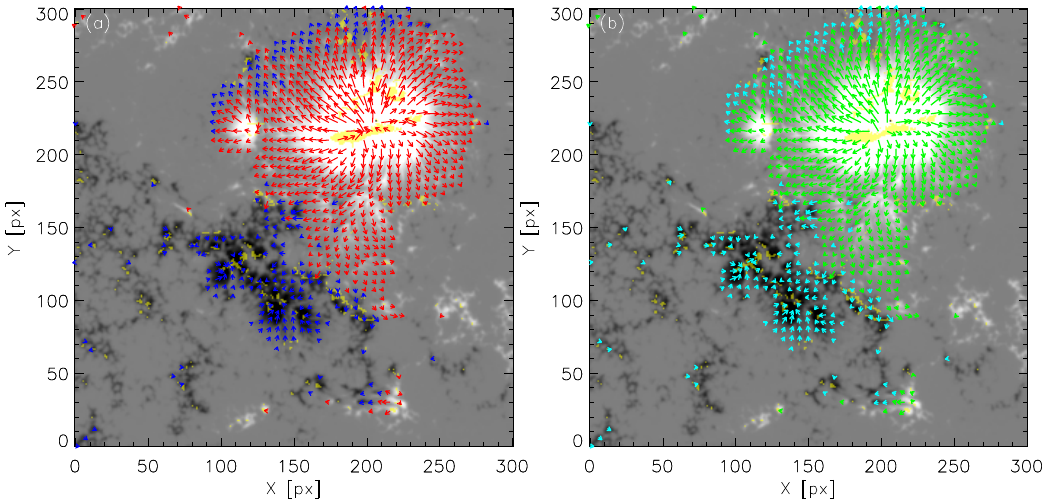}
\caption{As Figure~\ref{fig1}, but for the \emph{reliability-guided} scheme of Section~3.3. The area of disagreement is strongly reduced, and the agreement rate over the $B_{\rm tr}>400$~G mask increases from $91.7\%$ to $95.1\%$.}
\label{fig4}
\end{figure*}

\begin{figure*}[ht!]
\includegraphics[scale=0.8]{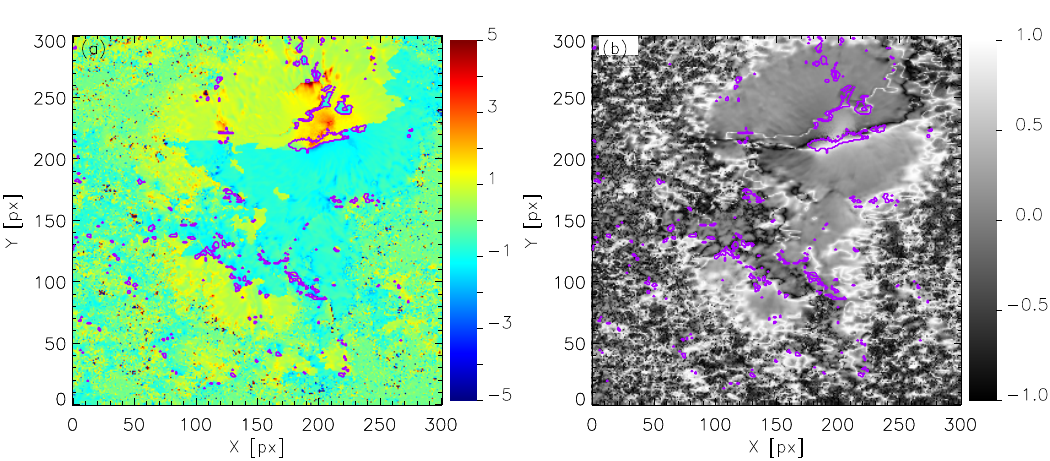}
\caption{As Figure~\ref{fig2}, but for the reliability-guided scheme.}
\label{fig5}
\end{figure*}

The reliability-guided scheme, which combines the two criteria with that guard, substantially reduces the disagreement. In Figure~\ref{fig4} the disagreeing area is strongly reduced, and the agreement over the $B_{\rm tr}>400$~G mask rises to $95.1\%$; it reaches $86.1\%$ at $B_{\rm tr}>100$~G. The improvement is also visible in the field itself, since in the map of $\zeta$ of Figure~\ref{fig5}a the region of negative $\zeta$ is largely removed and the residual disagreements of panel~(b) are found preferentially where $|\delta B_v|$ is large, i.e.\ where the two instruments give strongly different estimates of the out-of-plane component. Those pixels are the ones for which the measurement uncertainty, rather than the choice of the equation, is the limiting factor, and we return to them below.

The thresholds used here were selected from a two-dimensional scan performed on the primary FDT--HMI event. We did not retain the single highest-scoring pair for that event. Instead, we selected a pair that lies in a broad interval over which the agreement changes weakly and that also preserves the improvement for the independent 2025 September 23 event. These thresholds are empirical operating parameters rather than universal constants. Neither condition number uses the reference disambiguation to select an equation, although agreement with the reference was used during the initial scan and during the subsequent validation.

Table~\ref{tab:thresholds} quantifies the sensitivity for all ten configurations. For HRT--HMI we scanned $t_5$ and $t_6$ independently over $0.05$, $0.10$, $0.15$, $0.20$, and $0.30$. For FDT--HMI we scanned $t_5$ over $0.40$, $0.50$, $0.60$, $0.70$, and $0.80$, and $t_6$ over $0.15$, $0.20$, $0.25$, $0.30$, and $0.35$. The table gives the a400 and a100 values at the adopted thresholds and their minimum and maximum over the complete grid. The adopted values are a compromise for each instrument pair rather than the maximum for every individual event. Every combination in the scanned grids nevertheless remains above the corresponding baseline combined solution in both metrics.

\begin{table*}[ht!]
\centering
\caption{Threshold sensitivity for the ten configurations. The adopted threshold pairs are $t_5=0.1,t_6=0.1$ for HRT--HMI and $t_5=0.7,t_6=0.25$ for FDT--HMI. The scanned grids contain 25 combinations for each instrument pair, with the ranges stated in the text. ``Selected'' gives the result at the adopted pair, and ``range'' gives the minimum and maximum over the complete grid. All values are percentages and follow the a400 and a100 definitions of Table~\ref{tab:cases}.}
\label{tab:thresholds}
\begin{tabular}{lccccc}
\hline
Event & $A$ & a400 selected & a400 range & a100 selected & a100 range \\
\hline
\multicolumn{6}{l}{HRT--HMI}\\
2022-03-17 & HRT & 83.16 & [82.28, 83.20] & 65.36 & [64.98, 65.44] \\
2023-10-13 & HRT & 93.09 & [92.82, 94.24] & 84.36 & [84.16, 85.31] \\
2024-10-13 & HRT & 95.02 & [93.99, 95.52] & 91.38 & [90.38, 91.99] \\
2022-03-17 & HMI & 86.39 & [84.93, 89.15] & 68.06 & [67.02, 70.37] \\
2023-10-13 & HMI & 91.89 & [91.63, 92.75] & 81.82 & [81.64, 82.43] \\
2024-10-13 & HMI & 94.68 & [93.28, 96.03] & 85.22 & [84.26, 86.18] \\
\hline
\multicolumn{6}{l}{FDT--HMI}\\
2024-10-07 & HMI & 95.08 & [94.34, 95.13] & 86.09 & [84.65, 86.21] \\
2025-09-23 & HMI & 96.31 & [95.71, 96.31] & 90.84 & [89.95, 91.01] \\
2024-10-07 & FDT & 81.84 & [81.64, 83.03] & 60.00 & [59.88, 60.22] \\
2025-09-23 & FDT & 91.90 & [91.55, 92.47] & 57.24 & [56.80, 57.38] \\
\hline
\end{tabular}
\end{table*}

The thresholds have also been checked against the propagated uncertainties. In most pixels flagged by the adopted values, the term in the rejected equation is below about three times its estimated uncertainty. The numerical threshold is therefore not used as a substitute for the error estimate. Instead, the error analysis verifies that the branch change occurs where the sign of that equation is already weakly determined. Some disagreements survive the reliability-guided selection, and they are concentrated in the umbra and in the moat of the positive spot (Figure~\ref{fig4}). To separate disagreements caused by low SNR in the SDM terms from candidates for genuine differences involving the reference field, we use the term SNRs $|D_5|/\sigma_{D_5}$ and $|N_6|/\sigma_{N_6}$ described in Appendix A. For an instrument without official error products, here FDT or HRT, the corresponding variances are estimated from the geometric closure residuals $|N_6-D_6|$ and $|N_5-D_5|$ after subtracting the propagated HMI contribution (panel d of Figure~\ref{fig6}). These residuals vanish only in the idealized case of noise-free, perfectly co-registered observations of the same vector field. In practice they also contain effects from resolution, PSF, formation height, and inversion assumptions, so the inferred uncertainties are conservative effective errors. Their statistical scale is checked independently against the weak-field estimates in Section~3.4.

\begin{figure*}[ht!]
\includegraphics[scale=0.8]{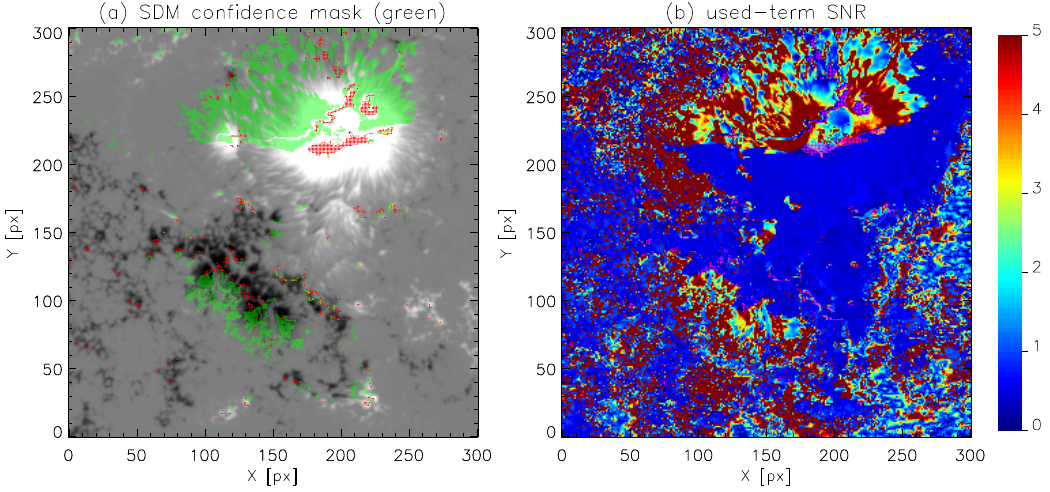}
\caption{Confidence mask and used-term SNR for the 2024 October 7 event. (a) $B_{\rm los}$ of the reliability-guided SDM solution in grayscale, with the confidence mask overlaid in green and the pixels where SDM and ME0 disagree marked in red/orange (outside/inside the mask). (b) SNR of the term used by the selected equation, $|D_5|/\sigma_{D_5}$ or $|N_6|/\sigma_{N_6}$; the same disagreeing pixels are marked in magenta.}
\label{fig7}
\end{figure*}

Figure~\ref{fig7} shows the resulting confidence mask, which requires that (i) the SNR of the used term exceeds three, (ii) the pre-flip out-of-plane component satisfies $|B_v^A|>3\sigma_{B_v^A}$, since the program first enforces $B_v\ge0$ before the $\zeta$ decision is taken, and (iii) the Valori criterion $|\delta B_v|<0.85$ holds. In panel~(a) the mask is overlaid in green on the LOS magnetogram, and the disagreeing pixels are marked in red outside the mask and in orange inside it. The mask covers $24.0\%$ of the pixels with $B_{\rm tr}>400$~G, but only $7.0\%$ of the disagreeing pixels lie inside it. Within the mask, $1.5\%$ of the pixels disagree with ME0, against $6.0\%$ outside it, so that disagreements are about four times rarer inside the mask. Since only $7.0\%$ of the disagreeing pixels lie inside the mask, most disagreements belong to pixels that fail at least one reliability condition. Panel~(b) shows that these pixels concentrate at used-term SNR values below three. For this event, therefore, most of the remaining SDM--ME0 disagreements are accounted for by the measurement uncertainty of the SDM terms themselves, while the pixels that survive inside the mask are candidates for genuine disagreements in which ME0 may be wrong.

\begin{figure*}[ht!]
\includegraphics[scale=0.8]{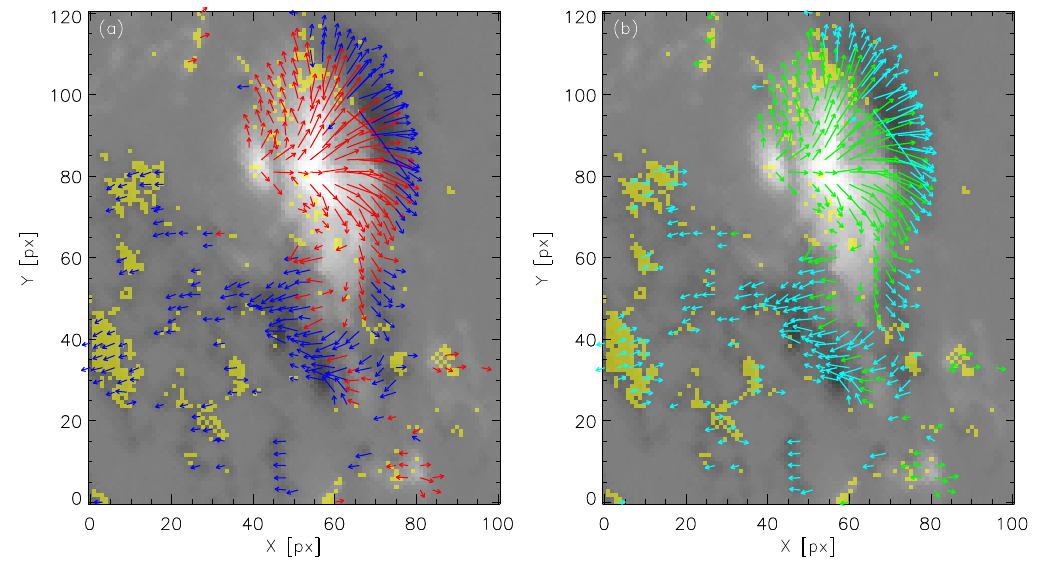}
\caption{As Figure~\ref{fig1}, but for the \emph{direct} configuration of the FDT--HMI pair, in which the FDT field is disambiguated using the HMI information and the reference ME0 is computed on the FDT data. The agreement over the $B_{\rm tr}>400$~G mask is $81.8\%$.}
\label{fig8}
\end{figure*}

We also disambiguated the FDT magnetogram of the same 2024 October 7 event, in the direct configuration of the FDT--HMI pair; the two resulting disambiguations are shown in Figure~\ref{fig8}. The magnetic field of the main spot is recovered well. The disagreements are confined to the moat on the northern side of the spot and to the surrounding weak-field area. Inside the umbra the SDM solution and the ME0 reference agree as well as they do over the rest of the strong-field region, and only $2\%$ of the pixels above $1500$~G disagree, in contrast to the reverse configuration, where a compact umbral patch is disambiguated in the opposite sense. The agreement with the reference ME0 is nevertheless the lowest of our sample, about 82\% (Table~\ref{tab:cases}). The most likely reason is the projection. FDT observes this region at $\cos\eta=0.59$, the smallest value in our sample, so that the transverse field of the disambiguated magnetogram is the most strongly foreshortened and the least information per pixel is available about it. The HMI side of the same pair has the largest $\cos\eta$, and it is also the side for which the agreement is highest. A favorable viewing geometry of the disambiguated magnetogram therefore works in favor of the recovery of the transverse field.

\subsection{Agreement rates and data quality across five events}
\label{sec:othercases}

Table~\ref{tab:cases} collects the agreement rates of the five events in both disambiguation directions. Throughout this section the reliability-guided scheme is compared with the baseline combined scheme of Section~\ref{sec:baseline}. The two use the same data, sub-domains, registration and reference ME0, so that the difference between them isolates the contribution of the reliability criteria.

We then applied the method to the three HRT--HMI events. The first of them is the active region used by \citet{2023Valori} (2022 March 17), shown in Appendix Figure~\ref{figA1}. Our agreement rate falls about 3 percentage points below the best value that they report for the same event. Two explanations are possible. The first is a difference in the ME0 product taken as reference. We examined this by having the PHI team produce ME0 solutions from our own magnetogram; they supplied three treatments of the weak-field pixels. Adopting the best of the three, a potential-field treatment, changes the agreement by less than one percentage point, and the other two are nearly indistinguishable from our own solution, so the reference product is unlikely to be the origin of the gap. The second is the choice of the disambiguated sub-domain. Their published work does not state the FOV that was used, and it reports a registration coefficient of $0.97$, against $0.94$ for ours. For this event the two spacecraft were separated by only about $27^\circ$, so the two projections of the field are similar and the reconstruction is correspondingly sensitive to how accurately the two images are co-registered. Adopting the reference pixel of their analysis lowers our coefficient from $0.94$ to $0.91$ and the agreement from $83.2\%$ to $80.0\%$. Different choices of sub-domain therefore come with different registrations and different agreement rates, and we regard the choice of sub-domain as a more likely origin of the offset than a difference between the two implementations. In addition, their analysis is performed on a field obtained from their own radiative transfer equation (RTE) inversion of the HRT data, while we use the Level-2 product of the PHI pipeline, so that the two 400~G masks are comparable rather than identical (compare our Appendix Figure~\ref{figA1} with their Figure~7c). Irrespective of the origin of the offset, the reliability-guided scheme improves this event by about two percentage points with respect to the baseline.

A different threshold pair is required for the HRT--HMI events. The values adopted for the FDT--HMI pair, $r_5=0.7$ and $r_6=0.25$, are not appropriate when HRT is the disambiguated instrument, and we therefore use $r_5=r_6=0.1$ for the HRT--HMI configurations and $r_5=0.7$, $r_6=0.25$ for FDT--HMI. The scans of the independent HRT--HMI events show a common region of weak sensitivity at low thresholds, approximately $r_5=0.1$ to $0.2$ and $r_6=0.05$ to $0.20$. The exact maximum moves with event and direction, and the adopted pair is not the maximum in every configuration. We retain it as a compromise because it lies in the common low-threshold interval and preserves a positive improvement in all six HRT--HMI configurations. Adjusting the thresholds for an individual event raises the agreement only by a small amount, while it would make the procedure dependent on the reference used for that event.

The study of \citet{2023Valori} was carried out early in the Solar Orbiter mission, when the separation angle between the two spacecraft was not close to the value that favors the method. The analysis of \citet{2022Valori} suggests that stereoscopic disambiguation is most effective for $\gamma$ near $40^\circ$, and we therefore added the event of 2024 October 13, for which $\gamma\simeq38^\circ$, to the sample. It is a single spot of negative polarity whose HMI and HRT field strengths agree closely at the same pixels, and it gives the highest agreement of the three HRT--HMI cases in the reverse configuration, $95.0\%$ for a400, together with the highest a100 of the whole sample, $91.4\%$. The most interesting feature of the event is a light bridge in the central umbra, visible in both rows of Appendix Figure~\ref{figA2}. In the HRT solution the SDM azimuth of the light-bridge field, which runs from northeast to southwest, is opposite to the direction returned by ME0, whereas in the HMI solution both SDM and ME0 give the northeast to southwest direction. Since HRT has no error products, the HMI side is the only one whose reliability can be assessed independently, and it places the light bridge outside the confidence mask (Appendix Figure~\ref{figA3}), where the SNR of the term that decides the sign is very low. The light bridge therefore belongs to the regime in which the sign of $\zeta$ is set by noise, which is exactly the population that the mask is designed to identify.

The event of 2023 October 13 is shown in Appendix Figure~\ref{figA4}. It is a single spot of positive polarity with a prominent light bridge on its western side. Here the two disambiguations agree in the HRT solution, and the disagreement appears instead in the HMI solution, where the official ME0 product and our own SDM solution return clearly different azimuths at the light bridge. The HMI observations of this region are strongly foreshortened, $\cos\eta\simeq0.65$, which is likely to degrade the ME0 solution itself. Using the HMI error products, we find that most of the disagreeing area lies outside the confidence mask (Appendix Figure~\ref{figA5}), so that this light bridge falls into the same category as the one discussed above, a region where the two instruments differ, the sign of $\zeta$ is decided by noise, and the reference disambiguation is itself uncertain.

The last event, 2025 September 23, is an FDT--HMI pair and gives the highest agreement of the sample, $96.3\%$ in the reverse configuration and $92.0\%$ in the direct one (Appendix Figure~\ref{figA6}). It is a single spot of positive polarity with a simple magnetic structure, observed at $\gamma\simeq39^\circ$, again close to the optimal separation. About $98\%$ of the pixels that disagree with the reference lie outside the confidence mask, so that almost all of the residual disagreement is accounted for by the uncertainty of the SDM terms rather than by a genuine difference of the disambiguations. The disagreeing pixels are concentrated in the moat north of the spot, while inside the umbra they coincide with pixels of large $|\delta B_v|$.

\section{Discussion}
\label{sec:discussion}

The first result of this work is that stereoscopic disambiguation can be applied, without any change to its formulation, to two different pairs of real instruments and to both directions of each pair. The five events analyzed here cover the HRT--HMI and FDT--HMI combinations, the high- and the low-resolution member of each pair as the instrument to be disambiguated, and separation angles between about $27^\circ$ and $70^\circ$. In all ten configurations the reliability-guided scheme improves the agreement with respect to the baseline combined scheme, with gains that range from 0.3 to 3.6 percentage points in a400 and from 0.3 to 4.4 percentage points in a100 and that are largest in the reverse FDT--HMI configurations. The criteria are applied pixel by pixel without reference disambiguation, and the same procedure improves all ten configurations across the two instrument pairs. The method is therefore not tied to the instrument pair for which it was first developed.

The events also show why the reliability criteria are needed in the first place. In the 2024 October 7 event the baseline combination fails inside the umbra of the main spot, where the two equations that enter the combination return opposite signs and where the choice between them is decided by the difference of two large LOS measurements, so that the disagreement between the two instruments in strong field determines the sign rather than the field itself. Once the criteria are applied, the umbral patch is no longer disambiguated in the opposite sense, and the agreement with the reference improves in every configuration of our sample. In the events in which one instrument observes the region far from the disk center, the disagreements that survive concentrate in the light bridges and in the surrounding weak field. These are pixels in which the terms that decide the sign of $\zeta$ are dominated by noise, and in which the reference ME0 solution is itself uncertain, so that neither product can serve as a standard. The confidence mask is what allows the two situations to be told apart.

The thresholds that decide whether a pixel is reliable form a single set for each instrument pair, chosen once on the first event of a pair and then verified on the others, rather than re-tuned event by event against the reference ME0. Their physical meaning is that of a threshold on the uncertainty of the term used by the selected equation. Expressing the thresholds in those terms requires an estimate of that uncertainty. That uncertainty is estimated in two ways. For HMI, whose official error products are available, it follows from propagating the error maps of the field strength, inclination and azimuth, as described in Section~3.4. For the PHI data, which have no such products, it is estimated from the two geometric closure residuals, $r_{\rm los}=N_6-D_6$ and $r_w=N_5-D_5$, which compare independent estimates of the LOS and of the out-of-plane components of the same pixel. In both cases the criteria flag a pixel when the term of the equation they reject has fallen below about three times its estimated uncertainty, so that they act where that term is dominated by noise. The criterion is applied to each pixel on its own, so that no a priori division of the active region is required, and for the pixels that it flags the rejected term is typically smaller than its estimated uncertainty, the large majority lying below three sigma. The criteria therefore change the equation only in the pixels where the choice between the two is decided by noise, and the same uncertainties enter the confidence mask used throughout this work.

The noise that enters the criteria has two parts. One is the statistical uncertainty of each inversion. For HMI it is propagated from the official error products, and for the other instrument it is contained in what the closure residuals measure. The other part is the difference between the two instruments at the same pixel, produced by their different spatial sampling and PSFs, by their formation heights and inversion assumptions, and by residual misregistration. This second part dominates in strong fields. In the umbra of the 2024 October 7 event the median of $|N_6-D_6|$ is about $1.4\times10^{3}$~G, whereas the $1\sigma$ uncertainty propagated from the HMI error products is about $4\times10^{1}$~G, so that the difference terms are limited by the agreement between the two inversions rather than by the error budget of either. In the weak field the residual falls to a few tens of gauss, and there the statistical part is no longer negligible. Because the quantities that decide the sign are differences of large components, the criteria respond to a property of the method itself rather than to a defect of a particular implementation. If official error products of the kind that HMI provides became available for the HRT and FDT data, the uncertainty of the terms could be propagated from both sides of a pair, so that the confidence mask would be built from the measured errors of both instruments rather than from the closure residuals of one of them. The closure residuals would still be required, however, because they measure a contribution that the error products of a single instrument do not contain.

The confidence mask separates the disagreements between SDM and the reference disambiguation into two populations. Those outside the mask are dominated by the measurement uncertainty of the terms that decide the sign of $\zeta$, so that they carry no information about the true azimuth; those inside the mask are the pixels for which the SDM solution is itself reliable, so that a disagreement with ME0 is more likely to indicate a pixel that the reference product disambiguates differently. This decomposition is what makes the comparison between SDM and a reference disambiguation quantitative rather than qualitative. For the 2024 October 7 event only $7\%$ of the disagreeing pixels belong to the second population, and those pixels are the ones that deserve individual scrutiny.

Two qualifications follow from the way the comparison is set up. The first concerns the reference. An official ME0 product exists only for HMI, so the HMI field is compared with it whenever HMI is the instrument being disambiguated, namely in the direct HRT--HMI and in the reverse FDT--HMI configurations; in the other two configurations, in which HRT or FDT is disambiguated, the reference is an ME0 solution that we compute ourselves on the same data. The absolute agreement rates therefore depend on which reference is available, and only configurations that share a reference can be compared with each other directly. The improvement produced by the reliability criteria, by contrast, is nearly the same for both references, as our cross-check on the 2022 March 17 event shows, where replacing our own ME0 with that of the PHI team changes the agreement by less than one percentage point. The second qualification concerns the viewing geometry. The instrument whose field is being disambiguated benefits from being observed far from the limb, and the two events with the highest agreement are those in which the projected field of the disambiguated instrument retains the largest fraction of its information, so that $\cos\eta$ acts as an empirical criterion for the selection of suitable cases. Those two events, 2024 October 13 and 2025 September 23, reach $95.0\%$ and $96.3\%$ in the reverse configurations of the two pairs (Table~\ref{tab:cases}), with the thresholds that are used for all events. Compared with the HRT--HMI pair, the FDT--HMI pair offers more freedom in finding cases observed at suitable angles, since FDT images the full disk and the target region is not restricted by the FOV of the high-resolution telescope.

The active region of \citet{2023Valori} is the only case of our sample for which an independent analysis of the same data is available, and we therefore treat it separately. The application they report disambiguates the HRT field with the HMI information, which is the reverse configuration of the HRT--HMI pair, and, as in every configuration in which HRT is the instrument being disambiguated, the reference is an ME0 solution computed on the HRT field. Only the direct configuration of this pair, in which HMI is the instrument being disambiguated, is compared with the official HMI ME0 product. Over the strong-field pixels our agreement falls about 3 percentage points below the value that they quote. The tests described in Section~\ref{sec:othercases} point to the choice of the disambiguated sub-domain rather than to the method, and they show that the different HRT inversion used in the two analyses leaves the two 400~G masks comparable rather than identical. Part of the difference is in addition one of definition, since their agreement rate is evaluated over a different pixel set, restricted to the pixels that their ME0 implementation does not leave to the potential-field treatment, so that the two numbers do not measure the same quantity. 

The limitations of the present study are of four kinds. The first concerns the size of the sample. Five events suffice to show that the method can be applied to both pairs and to identify the regimes in which it needs care, but they do not allow the dependence on the observing geometry to be characterized, and the statement that a more favorable geometry raises the agreement remains empirical. The second concerns the uncertainty of the side of a pair that has no error products. Because the statistical error of that instrument cannot be propagated, its uncertainty is estimated from the closure residuals, which also contain the effects of residual misregistration resolution differences, PSF differences, formation height, and inversion assumptions. Where the residual yields a positive variance, the inferred value is a conservative effective uncertainty. Where the inferred variance is non-positive, the component is marked unresolved and no numerical upper bound is assigned. The third concerns the out-of-plane component when HMI is the reference instrument. The closure equations constrain only the LOS and $w$ components, because $B_v$ does not enter either of them, so the variance of $B_v$ is approximated by that of $B_w$; this is adequate for the mask but is not a complete characterization of the error.

The fourth limitation concerns the threshold values. They are empirical operating parameters rather than quantities derived uniquely from the SDM equations. Table~\ref{tab:thresholds} shows that their exact choice changes the measured agreement, especially for the HRT direct configurations, although all combinations in the scanned grids remain above the corresponding baseline in both metrics. The adopted values therefore represent a compromise for each instrument pair rather than a universal prescription. A new instrument combination should be selected once with a comparable threshold scan and then validated on an independent event.

\section{Conclusions}

We have applied stereoscopic disambiguation to five active regions observed simultaneously by SDO/HMI and SO/PHI, using both members of the HRT--HMI and FDT--HMI pairs as the instrument to be disambiguated. For each pair we established the data preparation and the registration procedure that its pixel scales and its FOV require, and we obtained a disambiguated vector magnetogram for each of the ten resulting configurations. The exercise shows that the method can be deployed across instrument combinations rather than being tied to the pair for which it was first developed.

Working from the events themselves, we identified a failure mode of the combined scheme. Inside the umbra of a strongly polarized spot the two available equations can return opposite signs, and the choice between them is then decided by the disagreement between the two instruments in strong field rather than by the field itself. We introduced the normalized condition numbers $r_5$ and $r_6$ of the two equations, which switch the solution to the complementary equation pixel by pixel without any preset region, together with a guard for the pixels in strong field. The reliability-guided scheme that results improves the agreement with the corresponding ME0 product in every configuration of our sample.

The thresholds form a single set for each instrument pair, selected from threshold scans and then held fixed across all events and both disambiguation directions. The exact numerical values are empirical, while the error analysis provides an independent check that the selected thresholds identify pixels in which the sign-determining term is weakly determined. For an instrument that has no error products, the variance of each term is estimated from the per-pixel squared values of the two closure residuals, $r_{\rm los}=N_6-D_6$ and $r_w=N_5-D_5$. The thresholds are set so that the flagged pixels are those in which the term of the rejected equation, $D_5$ or $N_6$, has fallen to about three times its estimated uncertainty, and the flagged population is therefore dominated by pixels in which the sign is set by noise. This independent error validation therefore supports the use of the criteria, and the same uncertainties enter the confidence mask used in the comparison with ME0.

The confidence mask shows that most of the remaining disagreement between SDM and ME0 is accounted
for by the uncertainty of the term that decides the sign of $\zeta$. In the events analyzed here, these disagreements concentrate at the light bridges and in the weak field around the spots, where the uncertainties are large. In the 2024 October 13 event the mask places the light bridge outside it, because the SNR of the deciding term is very low there, and in the 2023 October 13 event most of the disagreement around the light bridge also lies outside the mask, where the strong foreshortening of the HMI observations degrades the reference solution. The small subset of pixels that survives inside the mask is the one that deserves individual attention.

On the active region used by \citet{2023Valori} our agreement falls three percentage points below the value that they report for the same application, and the comparison indicates that the choice of the disambiguated sub-domain, rather than the method, most likely accounts for the difference. A natural next step is to apply the method to a larger sample of active regions with the FDT--HMI pair, whose wide FOV makes a systematic survey feasible, and to use the resulting vector fields to reconstruct the magnetic structure at the neutral lines.

The framework also anticipates the next generation of viewpoints. The observations analyzed in this work are obtained from spacecraft orbiting near the ecliptic plane, with the instantaneous separation angle varying between observing epochs. A third viewpoint at the L5 point would give a fixed $\gamma\simeq60^\circ$ with the Earth observations, and the Chinese Solar Polar-orbit Observatory (SPO) would extend the coverage to viewpoints over high solar latitudes, opening up the possibility of applying SDM to polar regions that are poorly sampled from near-ecliptic viewpoints. These future applications will provide opportunities to test the reliability criteria developed here under a wider range of viewing geometries and observational conditions. They will also motivate further development of the framework to exploit observations from more than two viewpoints, while accounting for measurement uncertainties and the compatibility of data acquired by different instruments.

\appendix
\section{Residual-based error estimation}\label{app:residual}

Let $A$ denote the instrument whose vector field is disambiguated and $B$ the reference instrument, and let $\gamma$ be the signed separation angle. For the side that possesses official error products (here HMI), the uncertainties of the LOS component and of the transverse component along the direction $w$ perpendicular to the A-side LOS follow from propagating the error maps of the field strength $f$, inclination $i$, and azimuth $a$, together with the correlation maps $\rho_{fi}$, $\rho_{ia}$, and $\rho_{fa}$. Writing $\alpha=a-\psi_w$, where $\psi_w$ is the solar-north azimuth of the $w$ direction, the components follow as
\begin{equation}
B_{\rm los}=f\cos i,\qquad B_w=f\sin i\cos\alpha,\qquad B_v=f\sin i\sin\alpha ,
\end{equation}
where the azimuth is first brought into the convention $\alpha\in[0,\pi]$ (equivalently, $\alpha\to\alpha+\pi$ wherever $B_v<0$), so that the out-of-plane component is non-negative by construction. Standard error propagation including the covariance terms then gives
\begin{align}
\sigma_{\rm los}^2 &= \left(\frac{\partial B_{\rm los}}{\partial f}\sigma_f\right)^2
  +\left(\frac{\partial B_{\rm los}}{\partial i}\sigma_i\right)^2
  +2\rho_{fi}\frac{\partial B_{\rm los}}{\partial f}
  \frac{\partial B_{\rm los}}{\partial i}\sigma_f\sigma_i, \\
\sigma_{w}^2 &= \left(\frac{\partial B_w}{\partial f}\sigma_f\right)^2
  +\left(\frac{\partial B_w}{\partial i}\sigma_i\right)^2
  +\left(\frac{\partial B_w}{\partial a}\sigma_a\right)^2 \nonumber\\
  &\quad +2\rho_{fi}\frac{\partial B_w}{\partial f}\frac{\partial B_w}{\partial i}\sigma_f\sigma_i
  +2\rho_{ia}\frac{\partial B_w}{\partial i}\frac{\partial B_w}{\partial a}\sigma_i\sigma_a
  +2\rho_{fa}\frac{\partial B_w}{\partial f}\frac{\partial B_w}{\partial a}\sigma_f\sigma_a ,\\
\sigma_{v}^2 &= \left(\frac{\partial B_v}{\partial f}\sigma_f\right)^2
  +\left(\frac{\partial B_v}{\partial i}\sigma_i\right)^2
  +\left(\frac{\partial B_v}{\partial a}\sigma_a\right)^2 \nonumber\\
  &\quad +2\rho_{fi}\frac{\partial B_v}{\partial f}\frac{\partial B_v}{\partial i}\sigma_f\sigma_i
  +2\rho_{ia}\frac{\partial B_v}{\partial i}\frac{\partial B_v}{\partial a}\sigma_i\sigma_a
  +2\rho_{fa}\frac{\partial B_v}{\partial f}\frac{\partial B_v}{\partial a}\sigma_f\sigma_a ,
\end{align}
with $\partial B_v/\partial f=\sin i\sin\alpha$, $\partial B_v/\partial i=f\cos i\sin\alpha$ and $\partial B_v/\partial a=f\sin i\cos\alpha$. The magnitude of the out-of-plane component that enters condition (ii) of the confidence mask is obtained from the same set of components as $|B_v^A|=\sqrt{B_{\rm tr}^2-B_w^2}$, which coincides with $f\sin i\sin\alpha$ for $\alpha\in[0,\pi]$.

\subsection{Inference from the geometric closure residuals}\label{app:closure}

For the side without official error products, we invert the two geometric closure residuals
\begin{equation}
r_{\rm los}=N_6-D_6,\qquad r_w=N_5-D_5,
\end{equation}
which vanish for noise-free, perfectly co-registered observations of the same vector field. Treating the squared residuals as variance estimates and subtracting the known-side contributions, the variances of the unknown side follow from
\begin{align}
\sigma_{r_{\rm los}}^2 &= \sigma_{\rm los}^{B,2}+\cos^2\gamma\,\sigma_{\rm los}^{A,2}
  +\sin^2\gamma\,\sigma_{w}^{A,2},\\
\sigma_{r_w}^2 &= \sin^2\gamma\,\sigma_{\rm los}^{A,2}
  +\cos^2\gamma\,\sigma_{w}^{A,2}+\sigma_{w}^{B,2}.
\end{align}
If the official errors are available for the A side (HMI as the disambiguated instrument), the B-side variances follow directly.
\begin{equation}
\sigma_{\rm los}^{B,2}=\sigma_{r_{\rm los}}^2-\cos^2\gamma\,\sigma_{\rm los}^{A,2}
  -\sin^2\gamma\,\sigma_{w}^{A,2},\qquad
\sigma_{w}^{B,2}=\sigma_{r_w}^2-\sin^2\gamma\,\sigma_{\rm los}^{A,2}
  -\cos^2\gamma\,\sigma_{w}^{A,2}.
\end{equation}
If instead the official errors are available for the B side (the configurations of this work in which HMI serves as the reference), we solve the $2\times2$ system
\begin{equation}
\begin{pmatrix}\sin^2\gamma & \cos^2\gamma\\ \cos^2\gamma & \sin^2\gamma\end{pmatrix}
\begin{pmatrix}\sigma_{\rm los}^{A,2}\\ \sigma_{w}^{A,2}\end{pmatrix}
=\begin{pmatrix}\sigma_{r_w}^2-\sigma_{w}^{B,2}\\
  \sigma_{r_{\rm los}}^2-\sigma_{\rm los}^{B,2}\end{pmatrix},
\end{equation}
whose solution is
\begin{equation}
\sigma_{\rm los}^{A,2}=\frac{a\sin^2\gamma-b\cos^2\gamma}{\sin^4\gamma-\cos^4\gamma},\qquad
\sigma_{w}^{A,2}=\frac{b\sin^2\gamma-a\cos^2\gamma}{\sin^4\gamma-\cos^4\gamma},
\end{equation}
with $a=\sigma_{r_w}^2-\sigma_{w}^{B,2}$ and $b=\sigma_{r_{\rm los}}^2-\sigma_{\rm los}^{B,2}$, clamped to non-negative values. The out-of-plane component $v$ does not enter the two closure residuals at all, because the rotation that carries the $A$-side LOS onto the $B$-side one is performed about the $v$ axis, so that $B_v$ is invariant under that rotation and does not enter either $r_{\rm los}$ or $r_w$. The closure equations therefore constrain only the LOS and $w$ variances of the unknown side, and $\sigma_{v}$ must come from elsewhere. When the official error products are available for the $A$ side (as in the configurations of this work), $\sigma_{v}^{A}$ follows from the propagation of the preceding subsection; when they are not, we approximate $\sigma_{v}^{A}\simeq\sigma_{w}^{A}$. The variances of the SDM terms entering the reliability criteria then follow from
\begin{equation}
\sigma_{D_5}^2=\cos^2\gamma\,\sigma_{w}^{A,2}+\sigma_{w}^{B,2},\qquad
\sigma_{N_6}^2=\sigma_{\rm los}^{B,2}+\cos^2\gamma\,\sigma_{\rm los}^{A,2},
\end{equation}
and the used-term SNR is $|D_5|/\sigma_{D_5}$ or $|N_6|/\sigma_{N_6}$ according to the equation selected by the reliability-guided scheme.

Two caveats apply. First, the squared closure residual provides an estimate of the effective variance of the unknown side only after subtracting the known-side contribution. When the resulting variance is positive, the estimate is conservative because it also absorbs residual misregistration, resolution and PSF differences, formation-height differences, and model imperfections. When the resulting variance is non-positive, the component is marked unresolved. It should not be interpreted as zero error but rather as an indication that the closure estimate cannot provide a numerical upper bound for this component. Second, the two closure equations constrain only the LOS and w directions. The v direction is approximated, which is acceptable for the confidence-mask diagnostic but should not be interpreted as a complete per-pixel error characterization.

\subsection{Weak-field diagnostics for the remaining events}\label{app:phi_noise}

\begin{figure*}[ht!]
\centering
\includegraphics[width=0.94\textwidth]{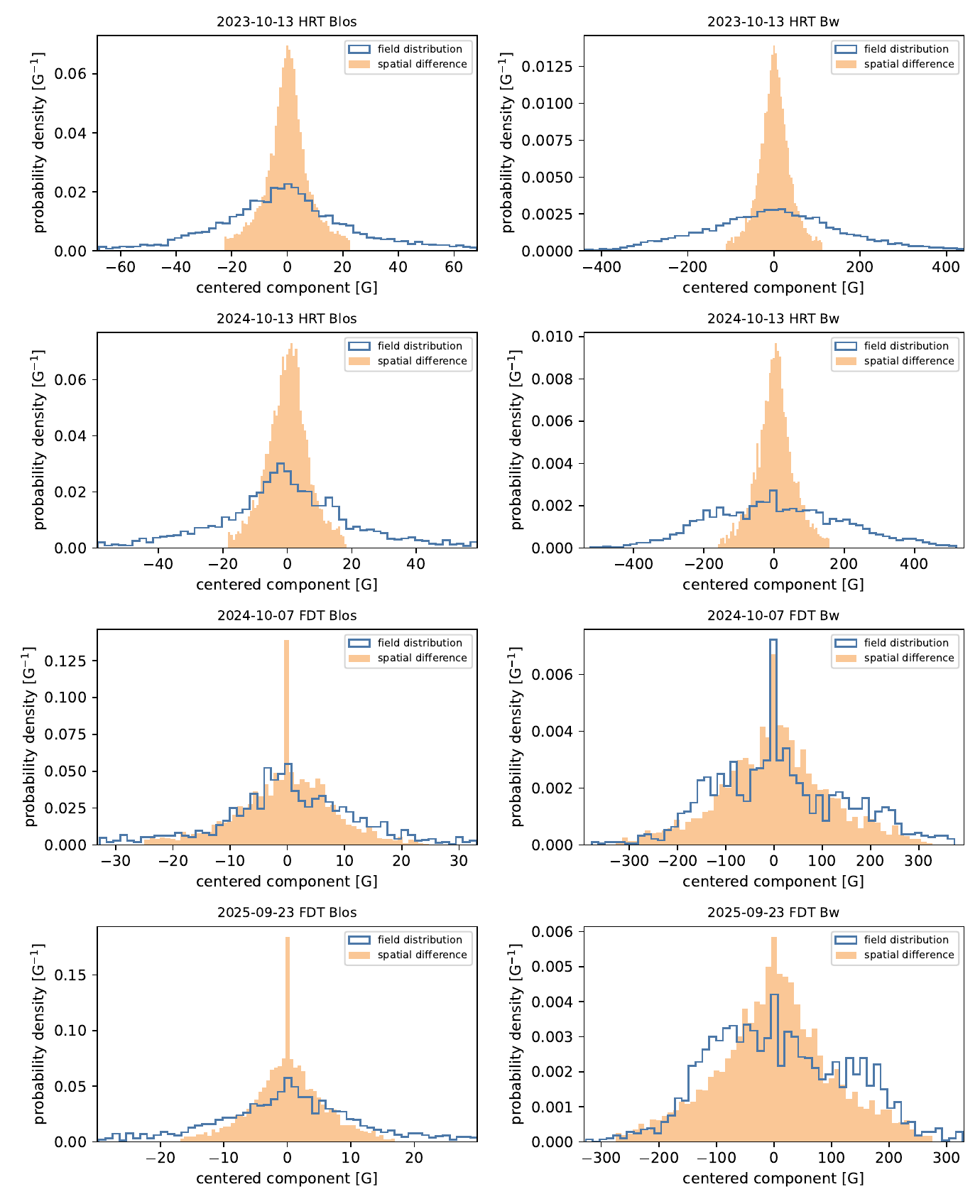}
\caption{Weak-field component distributions for the remaining four PHI products. The outlined histogram shows the centered component distribution from the selected tiles, and the filled histogram shows the spatial-difference distribution. The former includes real spatially organized weak field, while the latter is used for the statistical-noise estimate. HRT uses $20\times20$ pixel tiles and FDT uses $10\times10$ native pixel tiles. All vertical axes are probability densities in G$^{-1}$.}
\label{figAphiNoise}
\end{figure*}

\begin{figure*}[ht!]
\centering
\includegraphics[width=0.94\textwidth]{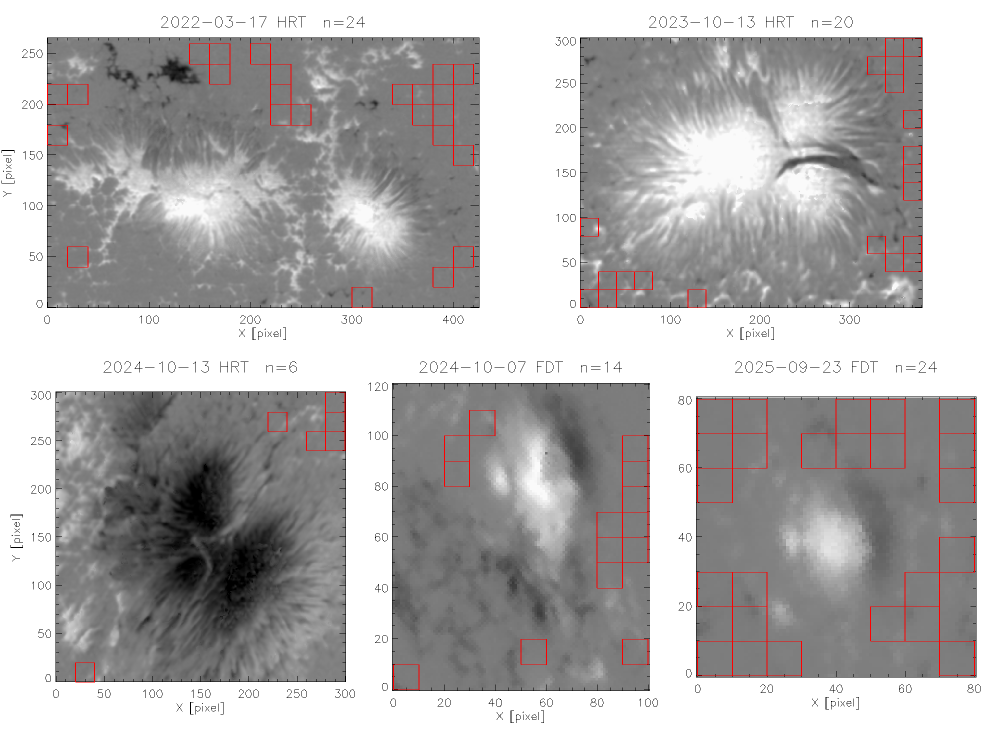}
\caption{Locations of the weak-field tiles used for the noise estimates. The backgrounds show PHI $B_{\rm los}$ on the native analysis grids, saturated at $\pm1500$~G, and the red boxes mark the selected tiles. HRT uses $20\times20$ pixel tiles and FDT uses $10\times10$ native pixel tiles. The number of tiles is given above each panel.}
\label{figAphiTiles}
\end{figure*}

Figure~\ref{figAphiNoise} shows the weak-field distributions for the four events not displayed in
Figure~\ref{fig:phi_noise_main}. In each panel the outlined histogram is the centered component distribution, which includes real weak-field structure, and the filled histogram is the spatial-difference distribution used for the statistical-noise estimate. Figure~\ref{figAphiTiles} shows the selected tiles on the PHI $B_{\rm los}$ maps. Both HRT and FDT are the disambiguated instruments. HRT uses $20\times20$ pixel tiles and FDT uses $10\times10$ native pixel tiles.

\section{Additional cases in the HRT--HMI and FDT--HMI configurations}\label{app:maps}

\begin{figure*}[ht!]
\includegraphics[scale=0.8]{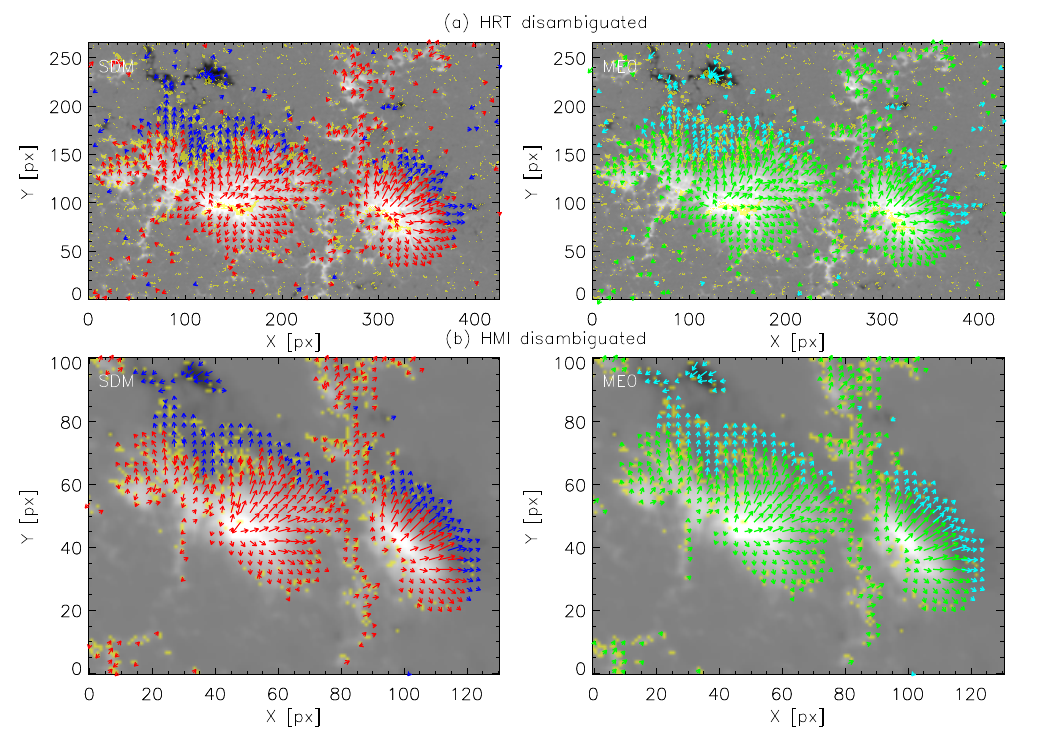}
\caption{SDM and ME0 disambiguations of the 2022 March 17 active region. (a) The reverse configuration, in which the HRT field is disambiguated using the HMI information, and (b) the direct configuration, in which the HMI field is disambiguated using the HRT information. In each row the left panel shows the SDM solution and the right panel the ME0 reference.}
\label{figA1}
\end{figure*}

\begin{figure*}[ht!]
\includegraphics[scale=0.8]{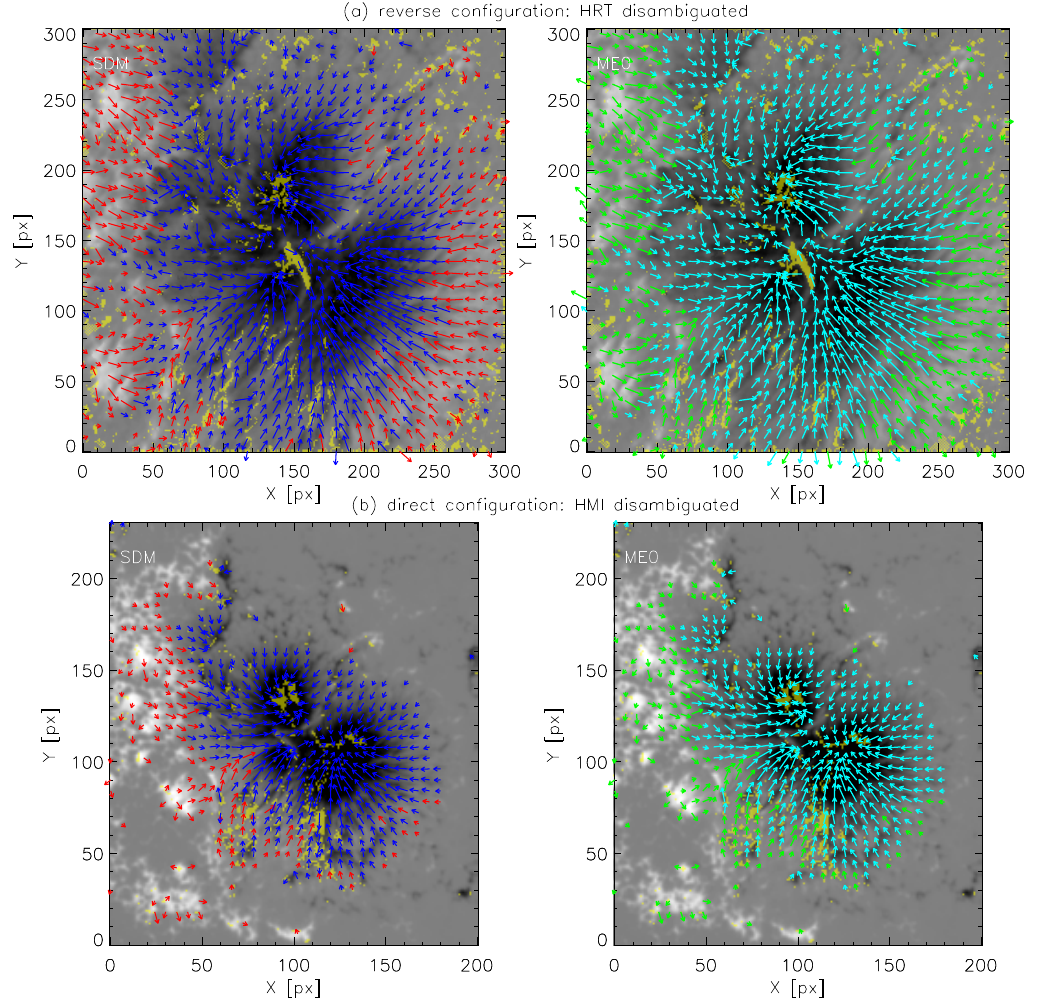}
\caption{As Figure~\ref{figA1}, but for the 2024 October 13 active region.}
\label{figA2}
\end{figure*}

\begin{figure*}[ht!]
\includegraphics[scale=0.8]{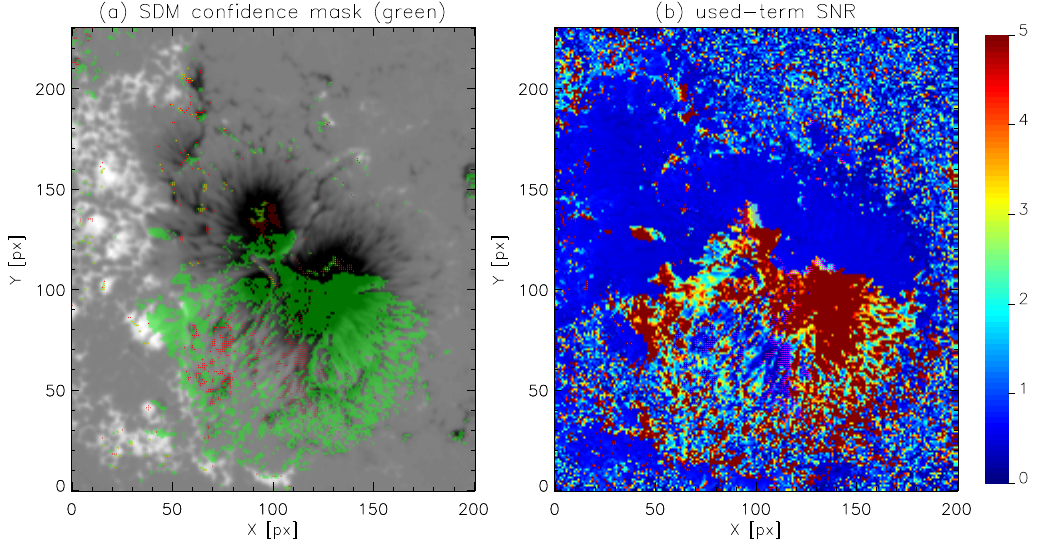}
\caption{As Figure~\ref{fig7}, but for the 2024 October 13 event, computed on the HMI magnetogram in the direct configuration.}
\label{figA3}
\end{figure*}

\begin{figure*}[ht!]
\includegraphics[scale=0.8]{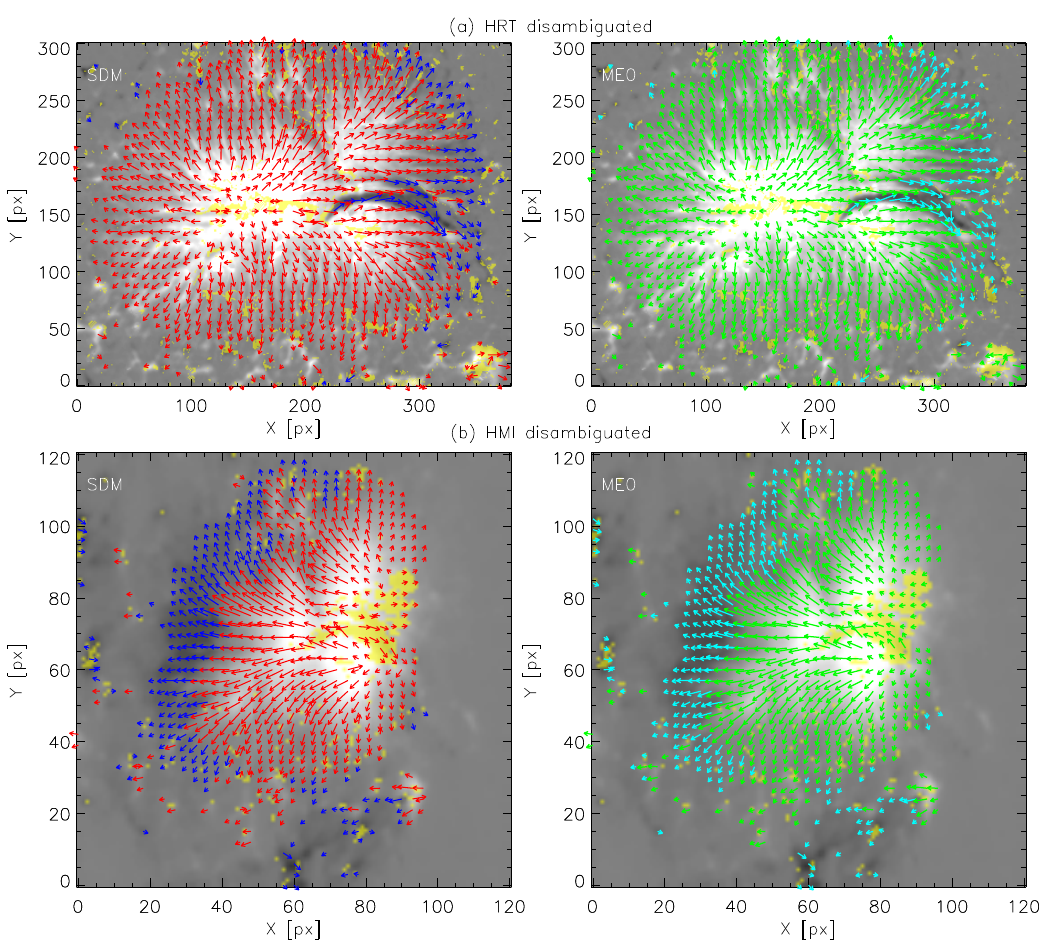}
\caption{As Figure~\ref{figA1}, but for the 2023 October 13 active region.}
\label{figA4}
\end{figure*}

\begin{figure*}[ht!]
\includegraphics[scale=0.8]{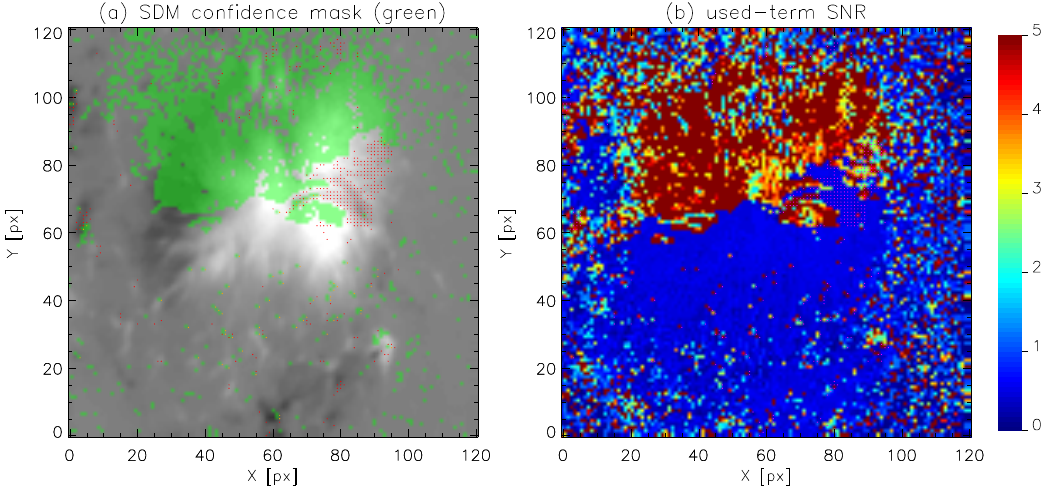}
\caption{As Figure~\ref{figA3}, but for the 2023 October 13 event.}
\label{figA5}
\end{figure*}

\begin{figure*}[ht!]
\includegraphics[scale=0.8]{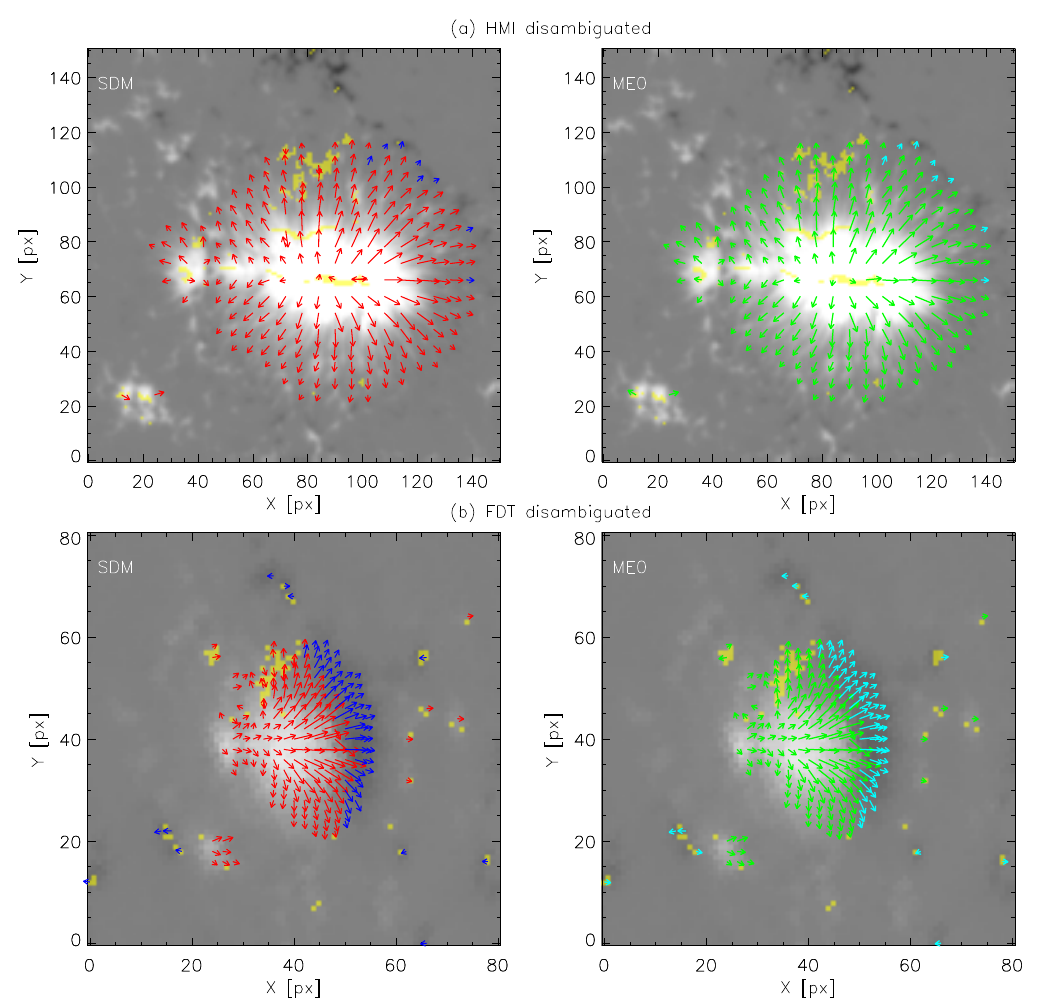}
\caption{As Figure~\ref{figA1}, but for the 2025 September 23 active region, the FDT--HMI pair with the highest agreement rate of our sample.}
\label{figA6}
\end{figure*}

This appendix collects the disambiguation maps of the remaining events (Figures~\ref{figA1}, \ref{figA2}, \ref{figA4} and \ref{figA6}) and the confidence masks of the two HRT--HMI events in which HMI is the instrument being disambiguated (Figures~\ref{figA3} and \ref{figA5}).

\normalem
\begin{acknowledgements}
The research was supported by National Key R\&D Program of China (Nos. 2022YFF0503800, 2021YFA0718600), the Strategic Priority Research Program of the Chinese Academy of Sciences (No. XDB0560000), China's Space Origins Exploration Program, the Specialized Research Fund of CMA Key Laboratory of Space Weather, NSFC under grant Nos. 42274201, 42150105, U2442202, and the Specialized Research Fund for State Key Laboratories, Scientific Research Foundation for the PhD (Huizhou University, 2023JB008). Solar Orbiter is a space mission of international collaboration between ESA and NASA, operated by ESA; the PHI data used here were obtained from the Solar Orbiter Archive, and we thank the SO/PHI team for making them available. The HMI data are courtesy of NASA/SDO and the HMI science team.
\end{acknowledgements}


\end{document}